# Phonon-enhanced dynamic electro-optic response in ferroelectric membranes

Yujie Zhu[1], Jiaxuan Wu[1], Aiden Ross[2], Venkatraman Gopalan[2], Long-Qing Chen[2], Jia-Mian Hu[1*]

*[1]Department of Materials Science and Engineering, University of Wisconsin-Madison, Madison, WI, 53706, USA*

*[2]Department of Materials Science and Engineering, The Pennsylvania State University, University Park, PA 16802, USA*

## Abstract

Dynamic electro-optic (EO) response, where an a.c. electric field is utilized to tune optical refractive index, underpins the application of a wide range of high-speed photonic and quantum devices. Although the d.c. EO responses of ferroelectrics have been investigated by both atomistic and continuum methods, theoretical and computational studies on the dynamic EO responses have remained scarce. Based on the thermodynamic theory of optical properties, we develop an analytical model to predict the dynamic EO tensor, dielectric loss, and quality factor of ferroelectric membranes over a broad range of modulation electric field frequency, varying from quasi d.c. to a few terahertz. Our calculations demonstrate orders-of-magnitude enhancement in the dynamic EO responses of nanometer-thick $BaTiO_3$ and $LiNbO_3$ membranes in the millimeter-wave regime, enabled by cavity-enhanced resonant piezoelectric coupling between acoustic phonons and polarization. This strategy of phonon-enhanced dynamic EO response and corresponding materials design rules can be extended to enhance dynamic piezoelectric, elasto-optic, and nonlinear optical properties of ferroelectric materials.

*E-mail: jhu238@wisc.edu

# I. Introduction

Electro-optic (EO) response broadly refers to the electric-field modulation of the optical properties of materials. Many studies in electro-optics are focused on the modulation of the refractive index of the material (Pockels effect) by a d.c. or microwave (typically up to a few GHz) electric field. This capability is critical to the development of high-speed photonic devices and microwave-to-optical transducers [1,2]. Common EO materials include $BaTiO_3$ [3–6] , $LiNbO_3$ [7] and recently $SrTiO_3$ [8,9] due to their large Pockels effect. Recent experimental efforts on dynamic EO response in ferroelectrics have increasingly employed modulation electric fields at frequencies ranging from tens of GHz up to a few terahertz (THz) [10–18], with potential applications to millimeter-wave (mmW, typically 30-300 GHz) and THz communication with higher-speed and larger bandwidth [19–21].

Theory of d.c. EO response is relatively well-established. The d.c. linear EO response is characterized by the Pockels tensor $r_{ijk}(\omega;0)$, which is defined via $\Delta B_{ij}(\omega) = r_{ijk}(\omega;0)E_k(0)$, with $i,j,k$=1,2,3 typically defined in the crystal physics coordinate system and ‘0’ indicating a d.c. electric field. The optical impermeability tensor $B_{ij}(\omega)$ is the inverse of the relative permittivity tensor $\mathbf{\kappa}_r$ at the optical frequency $\omega$, with $B_{ij}=[\mathbf{\kappa}_r^{-1}]_{ij}$. Based on a Hamiltonian with coupled electronic and ionic configurational coordinates and a coupled anharmonic oscillator model, Garrett [22] showed that a d.c. EO coefficient $r(\omega;0)$ is proportional to the second-order nonlinear susceptibility $\chi^{(2)}(\omega \pm 0;\omega,0)$ and inversely proportional to $n_{\mathrm{o}}^4$, where $n_{\mathrm{o}}$ is a scalar optical refractive index. The nonlinear susceptibility tensor, $\chi_{ijk}^{(2)}(\omega \pm 0;\omega,0)$, quantifies the optical-frequency polarization induced by an optical electric field and a d.c. electric field, $\Delta P_i^{(2)}(\omega) = 2\kappa_0\chi_{ijk}^{(2)}(\omega \pm 0;\omega,0)E_j(\omega)E_k(0)$, with $\kappa_0$ denoting the vacuum permittivity. Garrett further showed [22] that $\chi^{(2)}(\omega \pm 0;\omega,0)$ can be expanded into the product of the linear susceptibilities of the electronic and ionic configurational coordinates by analytically solving the coupled equations of motion for these two coordinates. While conceptually inspiring, this work treats all physical quantities as scalars and omits the crystal symmetry of specific materials.

Recently, Ross *et al*. [23] defined the lattice polarization vector $\mathbf{P}^{\mathrm{L}}$ and the electronic polarization vector $\mathbf{P}^{\mathrm{e}}$ based on the modern theory of polarization, and developed thermodynamic theory of optical (e.g., thermo-optic, elasto-optic, and EO) properties that incorporates the coupling among $\mathbf{P}^{\mathrm{L}}$, $\mathbf{P}^{\mathrm{e}}$, and the stress tensor. Within this new theoretical framework, they derived a general expanded form of the Pockels tensor that separates the contributions from the dynamical excitation of $\mathbf{P}^{\mathrm{L}}$ and $\mathbf{P}^{\mathrm{e}}$, i.e., $r_{ijk}=r_{ijk}^{\mathrm{L}}+r_{ijk}^{e}=\kappa_0 f_{ijm}^{\mathrm{L}}\chi_{mk}^{(1),\mathrm{L}}+r_{ijk}^{\mathrm{e}}=\kappa_0 f_{ijm}^{\mathrm{e}}\chi_{mk}^{(1),\mathrm{e}}$. Here, $\chi_{mk}^{(1),\mathrm{L}}$ and $\chi_{mk}^{(1),\mathrm{e}}$ are the linear dielectric susceptibilities of $\mathbf{P}^{\mathrm{L}}$ and $\mathbf{P}^{\mathrm{e}}$, respectively; $f_{ijm}^{\mathrm{L}}=\partial B_{ij}/\partial P_k^{\mathrm{L}}$ and $f_{ijm}^{\mathrm{e}} = \partial B_{ij}/\partial P_k^{\mathrm{e}}$ are defined as the polar-optical tensors [23]. By introducing an electronic polarization equation of motion [23], the theoretical model was then applied to analytically calculate the d.c. EO coefficient tensor $r_{ijk}(\omega;0)$ of $BaTiO_3$ and $LiNbO_3$ bulk crystals at different temperature and/or optical frequencies $\omega$ [23]. This approach was recently extended in the framework of dynamical phase-field model to predict spatially resolved d.c. EO tensor $r_{ijk}(\omega;0)$ in ferroelectrics with inhomogeneous domain structures [24].

At the atomic scale, density functional theory (DFT) calculations have been used to predict the d.c. EO tensor of ferroelectrics at 0 K [25–29]. A hybrid DFT-effective Hamiltonian method has been developed for realizing *ab initio* prediction of the d.c. EO response of ferroelectric materials under different temperatures and optical wavelengths [27,30]. Despite these studies of the EO responses of ferroelectric materials at the atomic [25–30] and continuum [3,23,24,31,32] scales, theoretical and computational works on the dynamic EO tensor, $r_{ijk}(\omega;\Omega)$, where $\Omega/2\pi$ is the temporal frequency of the modulation electric field, have remained scarce. Notably, under mmW and THz modulation electric fields, nonequilibrium dynamics of coupled lattice polarization and acoustic waves (coupled optical and acoustic phonon modes) critically influence the dielectric and mechanical susceptibilities [33,34], but the effect of such coupled mode dynamics on complex-valued EO tensor has not yet been studied.

In this article, based on the thermodynamic theory of optical properties of ferroelectrics [23], we develop an analytical model to predict the dynamic EO tensor $r_{ijk}(\omega;\Omega)$, the associated dielectric loss and quality factor of single-domain ferroelectric membranes. Here, the optical frequency $\omega/2\pi$ is on the order of $10^{14}$ Hz, while $\Omega/2\pi$ varies broadly from d.c. to a few THz. Freestanding membranes allows resonant piezoelectric coupling between cavity acoustic phonons and lattice polarization [33,34], which can significantly enhance $r_{ijk}(\omega;\Omega)$ as will be discussed later. Membranes of archetypal ferroelectric EO materials, $BaTiO_3$ (BTO) and $LiNbO_3$ (LNO), are used as examples. Specifically, in 50-nm-thick BTO and LNO membranes, our analytical calculations indicate orders-of-magnitude enhancement in the modulus of $r_{131}(\omega;\Omega)$ in the mmW regime. The frequency-dependent dielectric loss and quality factor are also analytically calculated.

## II. Analytical model for the dynamic electro-optic tensor of single-domain ferroelectrics

The dynamic EO response characterizes the change in the optical-frequency refractive index $n_{i'}$ induced by a dynamic electric field, where $i' = 1', 2', 3'$ are the principal axes of the index ellipsoid. In the crystal physics coordinate system ($i, j, k$=1,2,3), the dynamic EO tensor $r_{ijk}(\omega;\Omega)$ quantifies the change in the optical impermeability tensor $B_{ij}$ induced by a dynamic electric field $E_k$, i.e.,

$$\Delta B_{ij}(\omega^{\pm}) = B_{ij}(\omega^{\pm})\Big|_{E_k(\Omega)} - B_{ij}(\omega^{\pm})\Big|_{E_k=0} = r_{ijk}(\omega;\Omega)E_k(\Omega). \tag{1}$$

Next, we connect $r_{ijk}(\omega;\Omega)$ to the second-order dynamical susceptibility $\chi_{ijk}^{(2)}(\omega^{\pm};\omega,\Omega)$, which is associated with the creation of an upper ($\omega^{+}=\omega+\Omega$) and a lower ($\omega^{-}=\omega-\Omega$) frequency sideband via the sum and difference frequency generation (SFG and DFG), respectively. We begin by writing the total polarization of the ferroelectric $P_i$ ($=P_i^{\mathrm{L}}+P_i^{\mathrm{e}}$) under simultaneous application of an optical electric field ($\omega$) and a lower-frequency electric field ($\Omega$) as, $P_i=P_i^0+\Delta P_i^{(1)}+\Delta P_i^{(2)}+\ldots$, where $P_i^0$ is the zero-field (spontaneous) polarization. $\Delta P_i^{(n)}$ ($n$=1,2,…) refer to the field-induced polarization components. The first-order components $\Delta P_i^{(1)}(\omega)$ and $\Delta P_i^{(1)}(\Omega)$ are related to the linear dielectric susceptibilities $\chi_{ij}^{(1)}$ with $\Delta P_i^{(1)}(\omega)=\kappa_0\chi_{ij}^{(1)}(\omega)E_j(\omega)$, and so forth for $\Delta P_i^{(1)}(\Omega)$. The second-order components $\Delta P_i^{(2)}$ include the second-harmonic components $\Delta P_i^{(2)}(2\omega)$ and $\Delta P_i^{(2)}(2\Omega)$, which are related to second-harmonic generation (SHG) susceptibility $\chi_{ijk}^{(2)}(2\omega)$ and $\chi_{ijk}^{(2)}(2\Omega)$ [35], respectively. As mentioned above, the dynamic EO tensor $r_{ijk}(\omega;\Omega)$ is related to SFG and DFG. The second-order polarization component induced by SFG can be written as,

$$\Delta P_i^{(2)}(\omega^{+}) = \kappa_0\chi_{ijk}^{(2)}(\omega^{+};\omega,\Omega)E_j(\omega)E_k(\Omega). \tag{2}$$

Letting $\Delta P_i^{(2)}(\omega^+) = \kappa_0[\Delta\boldsymbol{\kappa}_r(\omega^+)]_{ij}E_j(\omega)$, one has,

$$[\Delta\boldsymbol{\kappa}_r(\omega^+)]_{ij} = [\boldsymbol{\kappa}_r(\omega^+)]_{ij}\Big|_{E_k(\Omega)} - [\boldsymbol{\kappa}_r(\omega^+)]_{ij}\Big|_{E_k=0} = \chi_{ijk}^{(2)}(\omega^+;\omega,\Omega)E_k(\Omega). \quad (3)$$

Equation (3) suggests that a low-frequency electric-field $E_k(\Omega)$ can modulate the optical-frequency ($\omega^+$) relative permittivity via the SFG susceptibility $\chi_{ijk}^{(2)}$. Comparing Eqs. (1,3) yields $\Delta B_{ij}(\omega^+) = \Delta[\boldsymbol{\kappa}_r^{-1}(\omega^+)]_{ij}$. Using the matrix identity $\Delta(\mathbf{A}^{-1}) = -\mathbf{A}^{-1}(\Delta\mathbf{A})\mathbf{A}^{-1}$ and Eq. (3), $\Delta B_{ij}(\omega^+)$ can be further expressed as,

$$\Delta B_{ij}(\omega^+) = -[\boldsymbol{\kappa}_r^{-1}(\omega^+)]_{im}\chi_{mnk}^{(2)}(\omega^+;\omega,\Omega)[\boldsymbol{\kappa}_r^{-1}(\omega^+)]_{nj}E_k(\Omega), \quad (4)$$

Comparing Eqs. (1,4) results in the expression of $r_{ijk}(\omega;\Omega)$,

$$r_{ijk}(\omega;\Omega) = -[\boldsymbol{\kappa}_r^{-1}(\omega^+)]_{im}\chi_{mnk}^{(2)}(\omega^+;\omega,\Omega)[\boldsymbol{\kappa}_r^{-1}(\omega^+)]_{nj}, \quad (5)$$

We can similarly connect $r_{ijk}(\omega;\Omega)$ to the DFG susceptibility $\chi_{mnk}^{(2)}(\omega^-;\omega,\Omega)$. For tetragonal BTO and ferroelectric LNO, the relative permittivity and the optical impermeability tensors are diagonal in the crystal physics coordinate system, $B_{ii}=1/n_i^2$. Equation (5) therefore reduces to,

$$r_{ijk}(\omega;\Omega) = -\frac{\chi_{ijk}^{(2)}(\omega^+;\omega,\Omega)}{n_i^2(\omega^+)n_j^2(\omega^+)}, \text{no summation over } i,j. \quad (6)$$

Equation (6) is consistent with expression Garrett derived under the assumption of scalar quantities [22]. Using perturbation method, the SFG susceptibility $\chi_{ijk}^{(2)}(\omega^+;\omega,\Omega)$ can be expanded into the product of $\chi_{ii}^{(1),\mathrm{L}}$ and $\chi_{ii}^{(1),\mathrm{e}}$ (see details in Appendix A),

$$\chi_{ijk}^{(2)}(\omega^+;\omega,\Omega) \approx -\frac{1}{2}\kappa_0^2\chi_{ii}^{(1),\mathrm{e}}(\omega^+)\chi_{jj}^{(1),\mathrm{e}}(\omega)\left[C_{ijk}^{\mathrm{eee}}\chi_{kk}^{(1),\mathrm{e}}(\Omega) + C_{ijk}^{\mathrm{eeL}}\chi_{kk}^{(1),\mathrm{L}}(\Omega)\right], \text{ no summation over } i,j,k. \quad (7)$$

Here, $C_{ijk}^{\mathrm{ABC}} = \partial^3 f^{\mathrm{CM}}/(\partial P_i^A \partial P_j^B \partial P_k^C)$ A,B,C$\in${L,e}, denotes the third-order derivatives of the chemo-mechanical free energy density $f^{\mathrm{CM}}$ [36] near the zero-field polarization $P_i^0$. $f^{\mathrm{CM}}$ is the chemo-mechanical free energy that has $T, P_i^{\mathrm{L}}, P_i^{\mathrm{e}}, \varepsilon_{ij}, E_i$ as its natural variables, where $T$ is temperature and $\varepsilon_{ij}$ is total strain. Detailed expressions of $f^{\mathrm{CM}}$ for BTO and LNO along with the list of the materials parameters used for calculation are provided in Appendix B. Details of determining these parameters are provided in Appendix C. Equation (7) is applicable as long as the distribution of $P_i^0$ (zero-field/spontaneous polarization) is spatially uniform and $B_{ij}$ is a diagonal tensor. Substituting Eq. (7) into Eq. (6) leads to,

$$r_{ijk}(\omega;\Omega) = r_{ijk}^{\mathrm{L}}(\omega;\Omega) + r_{ijk}^{\mathrm{e}}(\omega;\Omega)$$

$$\approx \frac{\kappa_0^2}{2}\frac{\chi_{ii}^{(1),\mathrm{e}}(\omega^+)\chi_{jj}^{(1),\mathrm{e}}(\omega)}{n_i^2(\omega^+)n_j^2(\omega^+)}\left[C_{ijk}^{\mathrm{eeL}}\chi_{kk}^{(1),\mathrm{L}}(\Omega) + C_{ijk}^{\mathrm{eee}}\chi_{kk}^{(1),\mathrm{e}}(\Omega)\right]. \text{ no summation over } i,j,k. \quad (8)$$

The first and second term on the right of Eq. (8) represent the lattice and electronic contribution to the dynamical EO tensor, respectively. Given that $C_{ijk}^{\mathrm{eeL}}$ and $C_{ijk}^{\mathrm{eee}}$ are comparable in magnitude, and that $\chi_{kk}^{(1),\mathrm{L}}(\Omega)$ is expected to be much larger than $\chi_{kk}^{(1),\mathrm{e}}(\Omega)$, one has $|r_{ijk}^{\mathrm{L}}(\omega;\Omega)| >> |r_{ijk}^{\mathrm{e}}(\omega;\Omega)|$. Thus, Eq. (8) can be simplified into,

$$r_{ijk}(\omega;\Omega) \approx r_{ijk}^{\mathrm{L}}(\omega;\Omega) \approx \frac{\kappa_0^2 C_{ijk}^{\mathrm{eeL}}}{2} \frac{\chi_{ii}^{(1),\mathrm{e}}(\omega^+)\chi_{jj}^{(1),\mathrm{e}}(\omega)\chi_{kk}^{(1),\mathrm{L}}(\Omega)}{n_i^2(\omega^+)n_j^2(\omega^+)}. \quad \text{no summation over } i,j,k. \quad (9)$$

In Eq. (9), $\chi_{ii}^{(1),\mathrm{e}}(\omega^+)$, $\chi_{jj}^{(1),\mathrm{e}}(\omega)$, $n_i(\omega)$, and $C_{ijk}^{\mathrm{eeL}}$ are calculated analytically based on the landscape of the free energy density $f^{\mathrm{CM}}$ near $P_i^0$ (see Appendix C). Within one oscillation period of the modulation electric field, the lattice polarization $P_i^L$ changes dynamically, which should in turn modulate these $P_i^{\mathrm{e}}$-related quantities. However, their variations are negligible under a weak modulation electric field. For example, we estimate that the variation of $\chi^{(1),\mathrm{e}}$ remains below 0.5% of their zero-field value (see discussion at the end of Appendix A). Moreover, we assume $\chi_{ii}^{(1),\mathrm{e}}(\omega^+)$, $\chi_{jj}^{(1),\mathrm{e}}(\omega)$, $n_i(\omega)$, and $C_{ijk}^{\mathrm{eeL}}$ to be independent of local total strain $\varepsilon_{ij}$. Furthermore, the analytical calculation of optical-frequency $\chi^{(1),\mathrm{e}}$ and $n_i$ also omits the bidirectional coupling between electronic polarization and local electromagnetic fields [24], which would be acceptable for a single-domain ferroelectric membrane especially when the optical electric field only has an out-of-plane (*z* axis) component.

$\chi_{kk}^{(1),\mathrm{L}}(\Omega)$ depends strongly on strain and the associated mechanical boundary condition. In a mechanically clamped sample, the total strain $\varepsilon_{ij}$ is fixed. The corresponding $\chi_{kk}^{(1),\mathrm{L}}$ and dynamic EO tensor are denoted as $\chi_{kk}^{(1),\varepsilon}$ and $r_{ijk}^{\varepsilon}$, respectively. In an unclamped sample, the total strain $\varepsilon_{ij}$ varies with the lattice polarization $P_i^{\mathrm{L}}$ due to the piezoelectric coupling. In analogy to the DFT calculation of d.c. Pockels tensor [28,37], we expand the unclamped linear susceptibility of lattice polarization $\chi_{kk}^{(1),\mathrm{L},\sigma}$ and the dynamic EO tensor $r_{ijk}^{\sigma}$ into,

$$\chi_{kk}^{(1),\mathrm{L},\sigma}(\Omega) = \chi_{kk}^{(1),\mathrm{L},\varepsilon}(\Omega) + \frac{1}{\kappa_0}\sum_{m,n}\frac{\partial P_k^{\mathrm{L}}(\Omega)}{\partial \varepsilon_{mn}(\Omega)} d_{kmn}(\Omega), \quad \text{no summation over } k \quad (10\text{a})$$

$$r_{ijk}^{\sigma}(\omega;\Omega) = r_{ijk}^{\varepsilon}(\omega;\Omega) + r_{ijk}^{\mathrm{piezo}}(\omega;\Omega), \quad (10\text{b})$$

where $d_{kmn}(\Omega) = \partial\varepsilon_{mn}(\Omega)/\partial E_k(\Omega)$ is the dynamic piezoelectric tensor. $r_{ijk}^{\mathrm{piezo}}(\omega;\Omega) = p_{ijmn}^{\mathrm{piezo}}(\omega;\Omega)d_{kmn}(\Omega)$ describes the piezoelectric contribution to the EO tensor [28], where $p_{ijmn}(\omega;\Omega)$ describes the piezoelectric contribution to the dynamic elasto-optic tensor. Combining with Eq. (9), one can derive,

$$p_{ijmn}^{\mathrm{piezo}}(\omega;\Omega) = \frac{\kappa_0 C_{ijk}^{\mathrm{eeL}}}{2} \frac{\chi_{ii}^{(1),\mathrm{e}}(\omega^+)\chi_{jj}^{(1),\mathrm{e}}(\omega)}{n_i^2(\omega^+)n_j^2(\omega^+)} \frac{\partial P_k^{\mathrm{L}}(\Omega)}{\partial \varepsilon_{mn}(\Omega)}. \quad \text{no summation over } i,j \quad (11)$$

For completeness, we also write down the complete expression of dynamic elasto-optic tensor, i.e.,

$$p_{ijmn}(\omega;\Omega) = \frac{\partial B_{ij}(\omega)}{\partial \varepsilon_{mn}(\Omega)} = \left.\frac{\partial B_{ij}(\omega)}{\partial \varepsilon_{mn}(\Omega)}\right|_{\mathbf{P}^{\mathrm{L}}} + \sum_k \left.\frac{\partial B_{ij}(\omega)}{\partial P_k^L(\Omega)}\right|_{\varepsilon} \frac{\partial P_k^L(\Omega)}{\partial \varepsilon_{mn}(\Omega)}, \quad (12)$$

where first term on the right of Eq. (12) describes the effect of strain on $B_{ij}(\omega)$ under fixed lattice polarization, while the second term is equivalent to $p_{ijmn}^{\text{piezo}}(\omega;\Omega)$ in Eq. (11).

The calculation of dynamic EO tensor via Eq. (9) requires a knowledge of $\chi_{ii}^{(1),\text{e}}(\omega)$, $\chi_{ij}^{(1),\text{L}}(\Omega)$ and $d_{kmn}(\Omega)$. Upon applying a spatially uniform modulation electric field to a single-domain ferroelectric system, the oscillation of the electronic polarization $\Delta P_k^{(1),\text{e}}$ is spatially uniform. Therefore, $\chi_{ii}^{(1),\text{e}}$ and the corresponding optical refractive indices $n_i$ are also spatially unform and can be calculated analytically (see Appendix C).

By comparison, although the modulation dynamic electric field is spatially uniform in the membrane, cavity bulk acoustic wave (BAW), featuring spatially nonuniform mechanical displacement, can still be induced along the thickness direction (z-axis) due to the converse piezoelectric effect and the stress-free boundary conditions at the membrane surfaces [34]. The cavity BAW would in turn induce nonuniform cavity polarization waves of the same wavenumbers via the direct piezoelectric effect, as illustrated in Fig. 1(a). Thus, the polarization oscillation, $\Delta P_k^{(1)}$, is spatially inhomogeneous along the thickness direction and primarily contributed by the lattice polarization (i.e., $\Delta P_k^{(1)} \approx \Delta P_k^{(1),\text{L}}$), leading to a spatially varying $\chi_{ij}^{(1),\text{L}}(z, \Omega)$ and dynamic piezoelectric tensor $d_{kmn}(z, \Omega)$.

If ignoring the spatially nonuniform cavity polarization waves induced by cavity BAW, the thickness-averaged $\chi_{ij}^{(1),\text{L}}$ and $d_{kmn}$ can be derived analytically by linearizing the coupled equations of motion for lattice polarization $P_i^{\text{L}}$ and mechanical displacement $u_i$ and solving them in the frequency domain [34]. Application of the analytical approach in [34] to BTO and LNO membranes will be shown in Sec. III. For the more realistic case that contains high-order cavity polarization waves, $\chi_{ij}^{(1),\text{L}}$ and $d_{kmn}$ can be extracted from numerical simulations via dynamical phase-field model (DPFM, Appendix D). Sec. III will show the calculated $r_{ijk}^{\sigma}(\omega;\Omega)$, dielectric loss, and quality factor of ferroelectric BTO and LNO membranes, where $\chi_{ij}^{(1),\text{L}}$ and $d_{kmn}$ are evaluated via both analytical model and DPFM simulations.

## III. Phonon-enhanced dynamic EO response of ferroelectric BTO and LNO membranes

Let us start by considering a single-layer freestanding tetragonal BTO membrane as an initial example. The polar axis of BTO membrane is along the out-of-plane $x_3$ ($||[001]_c||z$) axis. We focus on enhancing the $r_{131}^{\sigma}$ ($=r_{51}^{\sigma}$) component, which can enable electric-field control of the coupling between TE- and TM-polarized optical light fields [38,39], as sketched in Fig. 1(a). The modulation electric field, $E_1(\Omega)$, is along the in-plane $x_1$ ($||[100]_c||x$) axis. The lattice polarization wave along $x_3$, $\Delta P_1^{\text{L}}(x_3,t)$, corresponds to E-mode transverse optical (TO) phonons.

At a fixed optical frequency $\omega$, all the quantities in Eq. (9), except $\chi_{11}^{(1),\text{L}}(\Omega)$, can be considered as constants, leading to a linear proportionality between $\chi_{11}^{(1),\text{L}}(\Omega)$ and $r_{51}(\omega;\Omega)$. To provide context for the discussion of analytical solutions and illustrate the electric-field excitation of cavity BAW and the resulting cavity polarization waves, we first perform a DPFM simulation by applying a broadband modulation electric-field pulse $E_1(t)$ to the membrane at t=0 ps. Figure 1(b-c) show the frequency-wavenumber spectra of the mechanical displacement $\Delta \tilde{u}_1(k_3, \Omega)$ and polarization $\Delta \tilde{P}_1^{\text{L}}(k_3, \Omega)$, obtained by the Fourier transform of $\Delta u_1(x_3, t)$ and $\Delta P_1^{\text{L}}(x_3, t)$ within the time frame of $t$=0-1000 ps, respectively. The simulations for Figs. 1(b,c) employ realistic gradient energy coefficient $G_{44}^{\mathrm{LL}}$ of BTO (Table 1), under which non-uniform ($k_3 \neq 0$) lattice polarization waves $\Delta P_1^{\mathrm{L}}(x_3,t)$ can be resolved.

As shown in Fig. 1(b), only odd-ordered cavity BAWs are excited via the converse piezoelectric coupling, with brightest peaks in the spectrum appearing at $n=k_3d/\pi=1,3,5\ldots$, where $d$=50 nm is membrane thickness. This is because the piezoelectric tensor $d_{kij}(\Omega)$ is only resonantly enhanced when the frequency of the applied electric field is equal to the frequency of the odd-ordered BAWs ($n=1,3,5\ldots$). These cavity BAWs will excite cavity polarization waves of the same wavenumber and frequencies via the direct piezoelectric coupling, as can be seen from the $\Delta\tilde{P}_1^{\mathrm{L}}(k_3, \Omega)$ spectrum shown in Fig. 1(c). The $k_3=0$ ($n=0$) mode polarization wave also appears in the $\Delta\tilde{P}_1^{\mathrm{L}}(k_3, \Omega)$ spectrum, which arises primarily from the direct excitation by the modulation electric field $E_1(\Omega)$.

Figure 1(d,e) further show the spectra of $\Delta\tilde{u}_1(k_3, \Omega)$ and $\Delta\tilde{P}_1^{\mathrm{L}}(k_3, \Omega)$, respectively, from a control DPFM simulation performed by using a $10^3$ times larger gradient energy coefficient $G_{44}^{\mathrm{LL}}$. In this case, although cavity BAW can be excited [Fig. 1(d)], the amplitudes of the $k_3 \neq 0$ mode polarization wave are strongly suppressed [Fig. 1(e)]. Under this condition (coexistence of $k_3 \neq 0$ BAWs and $k_3 \approx 0$ polarization wave), we derive the analytical formulae of the thickness-averaged unclamped $\chi_{11}^{(1),\mathrm{L},\sigma}(\Omega)$ by extending the theory in [34] to single-domain BTO membrane, given as,

$$\chi_{11}^{(1),\mathrm{L},\sigma}(\Omega) = \frac{1}{\kappa_0}\frac{1}{\mu_{11}^{\mathrm{L}}(\omega_{\mathrm{f}}^2 - \Omega^2) - \mathbf{i}\gamma_{11}^{\mathrm{L}}\Omega - 2h_{15}^0 e_{15}}, \tag{13}$$

where $h_{15}^0$ describes the strain-induced change in electric field under constant electric displacement $D$, with $h_{15}^0 = -(\partial E_1/2\partial\varepsilon_{13})_D = -\left(\frac{\partial^2 f^{\mathrm{CM}}}{2\partial P_1 \partial\varepsilon_{13}}\right)_D = 2c_{44}Q_{44}^{\mathrm{LL}}P_3^0$. $c_{44}$ is the zero-polarization elastic stiffness coefficient; $Q_{44}^{\mathrm{LL}}$ is the electrostrictive coefficient. $\omega_{\mathrm{f}} = \sqrt{K_{11}^{\mathrm{LL}}/\mu_{11}^{\mathrm{L}}}$ is the resonance frequency of E-mode TO phonons at the long wavelength limit ($k_3 \approx 0$), with $\omega_{\mathrm{f}}/2\pi$= 1.15 THz. $K_{11}^{\mathrm{LL}}$ is the local curvature of the free energy landscape at initial equilibrium with total strain fixed at the initial eigenstrain (see Appendix A); $\mu_{11}^{\mathrm{L}}$ is the relevant component of the effective mass tensor. $e_{15}(\Omega) = \frac{\partial\langle\Delta\varepsilon_{13}\rangle(\Omega)}{\partial P_1(\Omega)}$ is the thickness-averaged electromechanical coupling coefficient. Under low elastic damping (specifically, $\beta \ll \omega_{\mathrm{n}}^{\mathrm{ph}}/\Omega^2$), $e_{15}$ can be approximated as,

$$e_{15}(\Omega) \approx \frac{4h_{15}^0}{\rho d^2}\sum_{n}^{1,3,5\ldots}\left({\omega_{\mathrm{n}}^{\mathrm{ph}}}^2 - \Omega^2 - \mathbf{i}\beta\Omega^3\right)^{-1}, \tag{14}$$

where $\omega_{\mathrm{n}}^{\mathrm{ph}} = \sqrt{c_{44}/\rho}(n\pi/d)$ are the resonant frequencies of cavity BAWs calculated based on $c_{44}$. Therefore, $\omega_{\mathrm{n}}^{\mathrm{ph}}$ does not account for the shift caused by piezoelectric coupling to optical phonon mode. Following [40], we refer to $\omega_{\mathrm{n}}^{\mathrm{ph}}$ as the resonant frequencies of *uncoupled cavity* BAWs.

We proceed to calculate the room-temperature (300 K) $\chi_{11}^{(1),\mathrm{L},\sigma}(\Omega)$ and the corresponding $r_{51}^{\sigma}(\omega; \Omega)$ at the telecom wavelength of 1550 nm ($\omega/2\pi$=193.4 THz) based on Eqs. (9,13,14). The moduli of these two quantities are shown as the open symbols in Fig. 2(a). The analytically calculated $\chi_{11}^{(1),\mathrm{L},\sigma}(\Omega)$ agrees well with those extracted from DPFM simulations performed under large $G_{44}^{\mathrm{LL}}$, demonstrating the physical validity and high accuracy of both the analytical model and DPFM simulations. Moreover, by setting $\Omega=0$ in Eqs. (13,14), the resulting $\chi_{11}^{(1),\mathrm{L}}(0)=3485$ is consistent with the value obtained directly from the local curvature of the Landau free energy density under zero electric fields [41]. $\chi_{11}^{(1),\mathrm{L}}(0)$ and the resulting $r_{51}^{\sigma}(\omega;0)=1349$ pm/V are shown in the inset of Fig. 2(a). Applying the analytical model to a different optical wavelength 633 nm ($\omega/2\pi=473.6$ THz) yields a $r_{51}^{\sigma}(\omega;0)$ of 1399 pm/V, close to the experimental measurement of 1300 pm/V at 633 nm [42].

Both $r_{51}^{\sigma}$ and $\chi_{11}^{(1),\mathrm{L},\sigma}$ peak at the optical phonon resonance ($\Omega=\omega_{\mathrm{f}}$), which is in the THz regime at room temperature. The enhanced $\chi_{11}^{(1),\mathrm{L},\sigma}$ at the optical phonon resonance has previously been addressed in the framework of LGD theory [35,43]. At mmW frequencies ($\Omega/2\pi$: 30-300 GHz), as shown in Fig. 2(a), there exist both a resonance peak and an anti-resonance peak, where $r_{51}^{\sigma}$ and $\chi_{11}^{(1),\mathrm{L},\sigma}$ are strongly enhanced and suppressed, respectively, compared to off-resonance values. The frequencies of the resonance and antiresonance peaks can be utilized to evaluate the effective electromechanical coupling coefficient $k_{\mathrm{eff}}^{2}$ [44] , which quantifies the efficiency of the electrical-to-mechanical energy conversion (or vice versa) of a piezoelectric resonator. The resonance and anti-resonance peaks emerge due to the piezoelectric coupling between acoustic phonons and the optical phonons. Such piezoelectric coupling also leads to the softening of an acoustic phonon mode [40]. As a result, the frequencies of the resonance peaks, denoted as $\omega_{\mathrm{n}}^{\mathrm{ph,eff}}$, are moderately lower than $\omega_{\mathrm{n}}^{\mathrm{ph}}$. Under low damping ($\gamma_{11}^{L} \ll \mu_{11}^{\mathrm{L}}\omega_{\mathrm{f}}$ and $\beta \ll \omega_{\mathrm{n}}^{\mathrm{ph}}/\Omega^{2}$), $\omega_{\mathrm{n}}^{\mathrm{ph,eff}}$ can be estimated via,

$$\omega_{\mathrm{n}}^{\mathrm{ph,eff}}(\text{uniform } \Delta\mathbf{P}) \approx \sqrt{{\omega_{\mathrm{n}}^{\mathrm{ph}}}^{2} - \frac{8{h_{15}^{0}}^{2}}{K_{11}^{\mathrm{LL}}\rho d^{2}}}, n = 1,3,5,\ldots \tag{15}$$

When $\Omega=\omega_{\mathrm{n}}^{\mathrm{ph,eff}}$, $\chi_{11}^{(1),\mathrm{L},\sigma}$ is maximized with a modulus that can be approximated by,

$$\left|\chi_{11}^{(1),\mathrm{L},\sigma}(\Omega)\right|^{\mathrm{max}} \approx \frac{1}{\kappa_{0}} \frac{8{h_{15}^{0}}^{2}}{{K_{11}^{\mathrm{LL}}}^{2}\rho d^{2}\beta{\omega_{\mathrm{n}}^{\mathrm{ph,eff}}}^{3} + 8{h_{15}^{0}}^{2}\gamma_{11}^{\mathrm{L}}\omega_{\mathrm{n}}^{\mathrm{ph,eff}}}, n = 1,3,5,\ldots \tag{16}$$

Equation (16) indicates that the maximum of $|\chi_{11}^{(1),\mathrm{L},\sigma}|$ decreases as the order of cavity BAW phonon modes increases, which is consistent with the results in Fig. 2(a). The corresponding peak modulus of $r_{51}^{\sigma}$ can be evaluated as,

$$|r_{51}^{\sigma}(\omega;\Omega)|^{\mathrm{max}} \approx \frac{\kappa_{0}^{2}C_{131}^{\mathrm{eeL}}}{2} \frac{\chi_{11}^{(1),\mathrm{e}}(\omega^{+})\chi_{33}^{(1),\mathrm{e}}(\omega)}{n_{1}^{2}(\omega^{+})n_{3}^{2}(\omega^{+})} \left|\chi_{11}^{(1),\mathrm{L},\sigma}(\Omega)\right|^{\mathrm{max}}, \tag{17}$$

We now turn to discussing $|\chi_{11}^{(1),\mathrm{L},\sigma}|$ extracted from DPFM simulations performed under realistic $G_{44}^{\mathrm{LL}}$, in which case cavity BAW-induced $k_3 \neq 0$ polarization waves persist. As shown in Fig. 2(a), the DPFM-extracted $|\chi_{11}^{(1),\mathrm{L},\sigma}(\Omega)|$ is mostly similar to the case of $k_3=0$ polarization wave. However, the resonant peak frequencies of each cavity BAW phonon mode are lower than $\omega_{\mathrm{n}}^{\mathrm{ph,eff}}$ obtained under spatially uniform $\Delta\mathbf{P}$. Intuitively, this frequency reduction is reasonable because a portion of the energy of the cavity BAWs is transferred to $k_3 \neq 0$ cavity polarization waves. To understand this reduction quantitatively, we derive the resonant frequencies of BAW phonons with coexisting $k_3 \neq 0$ cavity polarization waves based on the theories in [33,34],

$$\omega_{\mathrm{n}}^{\mathrm{ph,eff}}(\text{nonuniform } \Delta\mathbf{P}) \approx \mathrm{Re}\left[\frac{n\pi}{d}\sqrt{\frac{(1-\mathbf{i}\beta\Omega)c_{44}^{\mathrm{eff}}}{\rho}}\right], \;\; n = 1,3,5\ldots \tag{18}$$

where $c_{44}^{\mathrm{eff}}$ is the frequency- and wavenumber-dependent elastic stiffness coefficient, given by,

$$c_{44}^{\mathrm{eff}} = c_{44} - \frac{{h_{15}^{0}}^{2}}{\mu_{11}^{\mathrm{LL}}(\omega_{\mathrm{f}}^{2}-\Omega^{2}) - \mathbf{i}\gamma_{11}^{\mathrm{L}}\Omega + G_{44}^{\mathrm{LL}}k_{3}^{2}}, \tag{19}$$

Figure 2(c) summarizes the $\omega_{\mathrm{n}}^{\mathrm{ph,eff}}$ of cavity BAW phonons with coexisting $k_3=0$ or $k_3 \neq 0$ polarization waves, which are calculated analytically based on Eqs. (15, 18). As shown, the analytically calculated values agree well with those extracted from DPFM simulations performed under large and realistic $G_{44}^{\mathrm{LL}}$, respectively, with more appreciable discrepancies at higher orders.

Figure 2(d,e) show the effect of elastic damping coefficient $\beta$ and polarization damping coefficient $\gamma_{11}^{\mathrm{L}}$ on the peak values of $|r_{51}^{\sigma}|$ at the $n=1$ BAW resonance, where $\Omega/2\pi=33.1$ GHz. These $|r_{51}^{\sigma}|$ values are evaluated based on $|\chi_{11}^{(1),\mathrm{L},\sigma}|$ extracted from DPFM simulations performed under realistic $G_{44}^{\mathrm{LL}}$. The dashed lines show the results based on $|\chi_{11}^{(1),\mathrm{L},\sigma}|$ calculated analytically via Eq. (16).

As shown in Fig. 2(d) where $\gamma_{11}^{\mathrm{L}}$ is fixed to $2\times10^{-7}$ $\Omega\cdot$m, $|r_{51}^{\sigma}|$ obtained from the analytically calculated $|\chi_{11}^{(1),\mathrm{L},\sigma}|$ agrees very well with those obtained from DPFM-extracted $|\chi_{11}^{(1),\mathrm{L},\sigma}|$ when $\beta$ is relatively low. When $\beta$ becomes sufficiently low, $|r_{51}^{\sigma}|$ is mainly determined by the $\gamma_{11}^{\mathrm{L}}$-related term in Eq. (16), thereby saturates. At large $\beta$ ($2\times10^{-12}$ s and above), the analytical solutions deviate more significantly from the DPFM simulations, because Eq. (16) is only applicable to underdamped system with relatively low damping. As further shown in Fig. 2(e) where $\beta$ is fixed to $10^{-14}$ s, the analytically calculated peak values of $|r_{51}^{\sigma}|$ agree well with DPFM-based results with $\gamma_{11}^{\mathrm{L}}$ in the range of $10^{-7}$~$10^{-4}$ $\Omega\cdot$m. At larger $\gamma_{11}^{\mathrm{L}}$ ($>10^{-4}$ $\Omega\cdot$m), DPFM-derived $|\chi_{11}^{(1),\mathrm{L},\sigma}|$ does not display noticeable enhancement at the n=1 BAW resonance, which makes it difficult to evaluate the corresponding $|r_{51}^{\sigma}|$ accurately and may indicate an overdamped system. Together, these results indicate that Eq. (16) can be used to rapidly estimate the peak value of $|r_{51}^{\sigma}|$ at the n=1 BAW resonance as long as the damping is not too high, despite that Eq. (16) is strictly only applicable to cavity BAWs with coexisting $k_3=0$ polarization waves.

The large $Q_{44}^{\mathrm{LL}}$ component of LNO (see Table 2 in Appendix B) can likewise be utilized to enhance the $r_{51}^{\sigma}$ component of the dynamic EO tensor. Similarly, we consider a single-domain LNO membrane with a polar axis ($x_3||[0001]$) along the thickness ($z$) direction. The modulation electric field $E_1(\Omega)$, which has the same waveform as the case of BTO, is along the $x_1$ ($||x||[11\bar{2}0]$) axis. Similarly to the case of BTO, $E_1(\Omega)$ would induce dynamical shear strain $\Delta\varepsilon_{13}$ via the $d_{15}$ component of piezoelectric tensor, thereby the transverse cavity acoustic phonons $\Delta u_1(x_3,t)$. The acoustic phonons would then induce coherent polarization wave via the coupling term $\partial P_1^{\mathrm{L}}/\partial\varepsilon_{13}$, hence resonantly enhancing $\chi_{11}^{(1),\mathrm{L},\sigma}$ and the resulting $r_{51}^{\sigma}$. Therefore, under such condition, the theoretical analyses and analytical formulae derived above for BTO can be applied directly to LNO.

Figure 3(a,b) show the analytically calculated modulus and imaginary part of $\chi_{11}^{(1),\mathrm{L},\sigma}$ along with the corresponding $r_{51}^{\sigma}$ calculated via Eq. (9), which agree very well with the DPFM results simulated under large $G_{44}^{\mathrm{LL}}$. In particular, $|r_{51}^{\sigma}|$ reaches a maximum of 1113.7 pm/V at $\Omega/2\pi=33.0$

GHz, corresponding to the resonant frequencies of $n$=1 cavity BAW mode. This enhancement in $|r_{51}^{\sigma}|$ from the $n$=1 BAW phonons are over 38 times larger than their d.c. value (~29.1 pm/V, see inset of Fig. 3(a)) However, this enhancement is lower than the two-orders-magnitude enhancement in BTO membrane under the same damping parameters (c.f., Fig. 2(a)), even though BTO and LNO have similar piezoelectric coupling strength, represented by $|h_{15}^{0}|$. Our analysis based on Eq. (16) indicates that the smaller enhancement is mainly attributed to the larger curvature of free energy landscape near the zero-field polarization in LNO, represented by $K_{11}^{\mathrm{LL}}(=\mu_{11}^{\mathrm{L}}\omega_{\mathrm{f}}^{2})$, which is almost 21 times larger than $K_{11}^{\mathrm{LL}}$ of BTO.

Figure 3(a) further shows the DPFM simulation results obtained under realistic (smaller) gradient energy coefficient $G_{44}^{\mathrm{LL}}$, which are largely similar to the case of large $G_{44}^{\mathrm{LL}}$. Likewise, the resonant frequency of the cavity BAW phonons with coexisting $k_3 \neq 0$ cavity polarization waves can be estimated analytically using Eqs. (18,19). Figure 3(c) summarizes the $\omega_{\mathrm{n}}^{\mathrm{ph,eff}}$ of the cavity BAW phonons with coexisting nonuniform ($k_3 \neq 0$ polarization waves) and uniform ($k_3 = 0$ polarization waves) $\Delta\mathbf{P}$. Compared to the case of BTO [Fig. 2(c)], the discrepancy between $\omega_{\mathrm{n}}^{\mathrm{ph,eff}}$ (uniform $\Delta\mathbf{P}$) and $\omega_{\mathrm{n}}^{\mathrm{ph,eff}}$ (nonuniform $\Delta\mathbf{P}$) is smaller, which is again due to the larger $K_{11}^{\mathrm{LL}}$ of the LNO.

Figure 3(d,e) show, respectively, the effect of the elastic damping $\beta$ and polarization damping $\gamma_{11}^{\mathrm{L}}$ on the peak value of $|r_{51}^{\sigma}|$ at the $n$=1 resonance of the cavity BAW phonons. As shown in Fig. 3(d), the deviation between analytical solutions and DPFM-derived results becomes appreciable when $\beta$ exceeds $8\times10^{-13}$ s. Moreover, $|r_{51}^{\sigma}|$ saturates only when $\beta$ decreases to the level of $10^{-18}$ s. These different features likewise result from the larger $K_{11}^{\mathrm{LL}}$ of LNO. Similarly, when $\beta$ is fixed to $10^{-14}$ s, the analytical calculation is consistent with DPFM simulations over a wide range of $\gamma_{11}^{\mathrm{L}}$ varying from $2\times10^{-7}$ $\Omega\cdot$m to $8\times10^{-4}$ $\Omega\cdot$m, as shown in Fig. 3(e). At larger $\gamma_{11}^{\mathrm{L}}$, the resonant enhancement is not appreciable, which again indicates a possibly overdamped system.

To quantitatively identify the boundary between underdamped and overdamped states, we analytically derive the quality factor $Q$ at the cavity BAW phonon resonance. We note that $Q = 0.5$ at the critically damped condition, while $Q > 0.5$ and $Q < 0.5$ correspond to the underdamped and overdamped regimes, respectively. To analytically derive $Q$, we rewrite $\chi_{11}^{(1),\mathrm{L},\sigma}(\Omega)$ shown in Eqs. (13,14) into the following form,

$$\chi_{11}^{(1),\mathrm{L},\sigma}(\Omega) = \chi_{11}^{(1),\mathrm{reg}}(\Omega) + \sum_{\mathrm{n}=1,3,5,\ldots} \left( \frac{\mathrm{A}_{\mathrm{n}}^{\mathrm{ph}}}{\Omega - z_{\mathrm{n}}^{\mathrm{ph}}} - \frac{\left(\mathrm{A}_{\mathrm{n}}^{\mathrm{ph}}\right)^{*}}{\Omega + \left(z_{\mathrm{n}}^{\mathrm{ph}}\right)^{*}} \right) + \frac{\mathrm{A}^{\mathrm{f}}}{\Omega - z^{\mathrm{f}}} - \frac{\left(\mathrm{A}^{\mathrm{f}}\right)^{*}}{\Omega + (z^{\mathrm{f}})^{*}}, \quad (20)$$

where $z_{\mathrm{n}}^{\mathrm{ph}} = \Omega_{\mathrm{n}}^{\mathrm{ph,eff}} - \mathbf{i}\Gamma_{\mathrm{n}}^{\mathrm{ph}}$, $z^{\mathrm{f}} = \Omega^{\mathrm{f}} - \mathbf{i}\Gamma^{\mathrm{f}}$ and their negative complex conjugates are the complex poles associated with the cavity BAW phonons and optical phonons, respectively. $\mathrm{A}_{\mathrm{n}=i}^{\mathrm{ph}}$, $\mathrm{A}^{\mathrm{f}}$, and their negative complex conjugates are the corresponding complex residues. $\Omega_{\mathrm{n}}^{\mathrm{ph,eff}}$ and the decay rate $\Gamma_{\mathrm{n}}^{\mathrm{ph}}$ allow for evaluating the natural frequency (i.e., the resonant frequency under zero damping) of the cavity BAW phonon mode, given by, $\Omega_0 = \sqrt{\left(\Omega_{\mathrm{n}}^{\mathrm{ph,eff}}\right)^2 + \left(\Gamma_{\mathrm{n}}^{\mathrm{ph}}\right)^2}$. Similarly, $\sqrt{\left(\Omega^{\mathrm{f}}\right)^2 + \left(\Gamma^{\mathrm{f}}\right)^2}$ is the natural frequency of the TO phonon mode. Expressions of $\chi_{11}^{(1),\mathrm{reg}}$, $\Omega_{\mathrm{n}}^{\mathrm{ph,eff}}$, $\Omega^{\mathrm{f}}$, $\Gamma_{\mathrm{n}}^{\mathrm{ph}}$, and $\Gamma^{\mathrm{f}}$ are provided in Appendix E.

For an underdamped or critically damped cavity BAW phonon mode, the quality factor is defined as $Q=\Omega_0/2\Gamma_{\mathrm{n}}^{\mathrm{ph}}$. Using the $n=1$ cavity BAW resonance as an example, and assuming low damping ($\gamma_{11}^{L} \ll \mu_{11}^{\mathrm{L}}\omega_{\mathrm{f}}$ and $\beta \ll \omega_{\mathrm{n}}^{\mathrm{ph}}/\Omega^2$), $Q$ can be approximated as,

$$Q \approx \frac{1}{\beta\omega_{\mathrm{n=1}}^{\mathrm{ph,eff}} + \dfrac{8{h_{15}^{0}}^{2}\gamma_{11}^{\mathrm{L}}}{\rho d^2 (K_{11}^{\mathrm{LL}})^2 \omega_{\mathrm{n=1}}^{\mathrm{ph,eff}}}}, \tag{21}$$

Figures 4(a,b) show the analytically calculated $Q$ at the $n=1$ cavity BAW resonance in 50-nm-thick BTO and LNO membranes, respectively, over a wide range of polarization damping coefficient $\gamma_{11}^{\mathrm{L}}$ and elastic damping coefficient $\beta$. Consistent with Eq. (21), $Q$ decreases as $\gamma_{11}^{\mathrm{L}}$ and $\beta$ increases. We further analytically calculate the frequency-dependent $Q$ by varying the thickness of BTO and LNO membrane at representative values of $\gamma_{11}^{\mathrm{L}}$ and $\beta$, as shown in Figs. 4(c,d). The analytical calculations agree well with $Q$ extracted from DPFM simulations (see details of extraction in Appendix D). We note that an ultrahigh $Q$ exceeding $4\times10^8$ at 3.6 GHz has recently been reported in a freestanding LNO piezoelectric resonator hosting laterally confined shear-mode deformation at millikelvin temperature [44], suggesting a low material loss in LNO at low temperature. For the present cavity BAW phonons (shear strain $\varepsilon_{13}$), our analyses indicate that simultaneously low polarization and elastic damping coefficients (e.g., $\beta=5.4\times10^{-20}$ s, $\gamma_{11}^{\mathrm{L}}=5.4\times10^{-10}$ $\Omega\cdot$m) results in a $Q$ of $4\times10^8$ at 3.6 GHz in a 475 nm-thick LNO membrane.

## IV. Conclusions

In summary, we developed an analytical model to predict the dynamic EO tensor of ferroelectric membranes over a wide frequency range of modulation electric field, and demonstrated resonant enhancement in the mmW frequency regime by cavity BAW phonons. This prediction is motivated by the well-established strategy of utilizing cavity BAW phonons to enhance the dynamic piezoelectric responses in acoustic resonator (e.g., [45]), and leverages the recently developed thermodynamic theory of optical properties [23] and analytical model of the thickness-dependent dynamic linear susceptibility in freestanding ferroelectric membranes [34]. As examples, we demonstrated the resonant enhancement of the $r_{51}$ component of the dynamic EO tensor at room temperature in single-domain BTO and LNO membranes. Simple analytical formulae are developed to predict the peak frequency and peak magnitude of resonantly enhanced dynamic EO response, the dielectric loss and quality factor $Q$. These formulae address the knowledge gap between coupled optical-acoustic phonon dynamics and optical properties and establish quantitative materials design rules for ferroelectrics with optimal dynamic EO response.

Specifically, Eqs. (16,17) indicate that high d.c. piezoelectric coupling ($h_{15}^{0}$), small curvature of the free energy landscape at the zero-field polarization $P_i^0$ (equivalently, large d.c. linear susceptibility), and low elastic damping are all critical to achieving strong enhancement of the dynamic EO response. Moreover, Eqs. (16-18) suggest opportunities of tuning both the resonant frequency and amplitude of the dynamical EO response by temperature, strain, and bias electric field in BTO and LNO, which can occur through the modulation of both $P_i^0$ and the curvature of energy landscape ($K_{11}^{\mathrm{LL}}$) [41]. More broadly, Eqs. (18,19) establish theoretical guidelines for tuning the group velocities, amplitude, and phases of high-frequency acoustic waves by static or dynamic electric field in BTO and LNO. Such electro-acoustic tuning can be extended to other ferroelectric/piezoelectric materials with potential applications to tunable acoustic devices [46].

Despite the broader implication of our findings in the field of electro-optics, acoustics, and microelectromechanical systems, we would like to point out that the present analytical model is limited to weak modulation electric field. When the amplitude of the modulation electric field is large, the center of polarization oscillation would shift away significantly from the value of zero-field polarization [41]. In that case, we expect that both the peak frequencies and magnitudes of the dynamic EO responses are strongly dependent on the magnitude of the modulation dynamic electric field, similarly to the nonlinearity of d.c. EO response [47]. Such nonlinear dynamic EO response will be reserved for future studies.

Finally, we remark that experimental demonstration of the predicted BAW-enhanced EO response should be feasible because cavity BAW phonons having resonant frequencies up to 220 GHz have been experimentally observed in nm-thick LNO membranes [48], and because nm-thick single-crystalline BTO membranes has been synthesized by a lift-off technique [49]. The strategy of using cavity BAW phonon resonance to enhance dynamical EO response can be readily extended to the other EO tensor components of BTO and LNO and other ferroelectric EO materials (e.g., ferroelectric nitrides [29,50,51]). In addition to freestanding membrane, an acoustic cavity may also be realized by using an elastically compliant substrate or acoustic Bragge reflector [52–54].

## Acknowledgement

This work is primarily supported by the US Department of Energy, Office of Science, Basic Energy Sciences, under Award Number DE-SC0020145 as part of the Computational Materials Sciences Program, including the formulation of the analytical model for the phonon-enhanced dynamical electro-optic response, and the refinement of the free energy expressions and coefficients for trigonal $LiNbO_3$ crystals in the framework of the thermodynamic theory of optical properties. A.R. acknowledges the support of the National Science Foundation Graduate Research Fellowship Program under Grant No. DGE1255832. V.G. and L-Q.C acknowledge support from the NSF DMREF grant DMR-2522897 on the design and discovery of EO materials. Dynamical phase-field simulations in this work were performed using Bridges at the Pittsburgh Supercomputing Center through allocation TG-DMR180076 from the Advanced Cyberinfrastructure Coordination Ecosystem: Services and Support (ACCESS) program, which is supported by NSF Grants No. 2138259, No. 2138286, No. 2138307, No. 2137603, and No. 2138296. The dynamical phase-field simulations also utilized the Perlmutter supercomputer at the National Energy Research Scientific Computing Center (NERSC), a U.S. Department of Energy Office of Science User Facility. The formulation of the frequency- and wavenumber-dependent elastic stiffness tensor and the corresponding concept of electroacoustic modulation as well as the analytical formulation of quality factor are partially supported by the Defense Advanced Research Projects Agency (DARPA) under Contract/Agreement No. HR0011269E205. The views, opinions, and/or findings expressed are those of the author(s) and should not be interpreted as representing the official views or policies of DARPA or the U.S. Government. Distribution statement: Approved for public release; distribution is unlimited. Partial support for manuscript preparation was provided by the Wisconsin MRSEC (DMR-230900) to support the efforts of J.W. on the co-development of the analytical model and free energy expression.

## Appendix A. Derivation of the sum frequency generation susceptibility

In the framework of the dynamical phase-field model of optical properties [24], the coupled equations of motion for the lattice polarization $P_i^{\mathrm{L}}$ and electronic polarization $P_i^{\mathrm{e}}$ are given by,

$$\mu_{ij}^{\mathrm{L}} \frac{\partial^2 P_j^{\mathrm{L}}}{\partial t^2} + \gamma_{ij}^{\mathrm{L}} \frac{\partial P_j^{\mathrm{L}}}{\partial t} = -\frac{\delta F^{\mathrm{tot}}}{\delta P_i^{\mathrm{L}}}, \tag{A1a}$$

$$\mu_{ij}^{\mathrm{e}} \frac{\partial^2 P_j^{\mathrm{e}}}{\partial t^2} + \gamma_{ij}^{\mathrm{e}} \frac{\partial P_j^{\mathrm{e}}}{\partial t} = -\frac{\delta F^{\mathrm{tot}}}{\delta P_i^{\mathrm{e}}}, \tag{A1b}$$

where $i,j$=1,2,3 are the coordinates in the crystal physics system. $\mu_{ij}^{\mathrm{L}}$ and $\mu_{ij}^{\mathrm{e}}$ are the mass coefficient tensors, while $\gamma_{ij}^{\mathrm{L}}$ and $\gamma_{ij}^{\mathrm{e}}$ are the phenomenological damping coefficient tensors of the lattice and electronic polarization, respectively. The symmetry of $\mu_{ij}^{\mathrm{L}}$, $\mu_{ij}^{\mathrm{e}}$ and $\gamma_{ij}^{\mathrm{L}}$, $\gamma_{ij}^{\mathrm{e}}$ is determined by the symmetry of a specific structural phase that hosts the lattice polarization $P_i^{\mathrm{L}}$ (Detail discussion is in Appendix C).

As shown by Eq. (2), the SFG susceptibility $\chi_{ijk}^{(2)}(\omega^+; \omega, \Omega)$ quantifies how simultaneous application of an optical-frequency ($\omega/2\pi \sim 10^{14}$ Hz) electric field and a lower-frequency electric field ($\Omega/2\pi$ is up to several THz) induces a dynamical polarization $\Delta P_i^{(2)}(\omega^+)$ that oscillates at a frequency of $\omega^+ = \omega + \Omega$. At such a high frequency, the lattice polarization $P_i^{\mathrm{L}}$, which has a THz-level resonant frequency, should be largely fixed to its value at zero electric field. Therefore, $\Delta P_i^{(2)}(\omega^+)$ is dominated by the oscillation of electronic polarization, i.e., $\Delta P_i^{(2)}(\omega^+) \approx \Delta P_i^{\mathrm{e},(2)}(\omega^+)$. As a result, $\chi_{ijk}^{(2)}(\omega^+; \omega, \Omega) = \chi_{ijk}^{(2),P^{\mathrm{L}}}(\omega^+; \omega, \Omega) + \chi_{ijk}^{(2),P^{\mathrm{e}}}(\omega^+; \omega, \Omega) \approx \chi_{ijk}^{(2),P^{\mathrm{e}}}(\omega^+; \omega, \Omega)$, is dominated by the electronic contribution, defined as,

$$\chi_{ijk}^{(2),P^{\mathrm{e}}}(\omega^+; \omega, \Omega) = \frac{1}{\kappa_0} \frac{\partial^2 \Delta P_i^{(2),\mathrm{e}}(\omega^+)}{\partial E_j(\omega) \partial E_k(\Omega)} \quad \text{no summation over } j, k \tag{A2}$$

For a ferroelectric layer that has a spatially uniform zero-field/spontaneous polarization $P_i^0$, the analytical expression of $\chi_{ijk}^{(2),P^{\mathrm{e}}}(\omega^+; \omega, \Omega)$, can be obtained by solving Eqs. (A1a,b) via perturbation method [24,55]. Specifically, we expand the lattice and electronic polarization oscillations as, $\Delta P_j^{\mathrm{L}} = \Delta P_j^{(1),\mathrm{L}} + \Delta P_j^{(2),\mathrm{L}} + \cdots$, $\Delta P_j^{\mathrm{e}} = \Delta P_j^{(1),\mathrm{e}} + \Delta P_j^{(2),\mathrm{e}} + \cdots$, and expand Eqs. (A1a,b) up to the second order,

$$\mu_{ii}^{\mathrm{L}} \frac{\partial^2 \Delta P_i^{(1),\mathrm{L}}}{\partial t^2} + \gamma_{ii}^{\mathrm{L}} \frac{\partial \Delta P_i^{(1),\mathrm{L}}}{\partial t} - G_{i1i1}^{\mathrm{LL}} \frac{\partial^2 \Delta P_i^{(1),\mathrm{L}}}{\partial x_1^2} + K_{ii}^{\mathrm{LL}} \Delta P_i^{(1),\mathrm{L}} = E_i, \tag{A3a}$$

$$\mu_{ii}^{\mathrm{e}} \frac{\partial^2 \Delta P_i^{(1),\mathrm{e}}}{\partial t^2} + \gamma_{ii}^{\mathrm{e}} \frac{\partial \Delta P_i^{(1),\mathrm{e}}}{\partial t} + K_{ii}^{\mathrm{ee}} \Delta P_i^{(1),\mathrm{e}} = E_i, \tag{A3b}$$

$$\begin{aligned} \mu_{ii}^{\mathrm{L}} \frac{\partial^2 \Delta P_i^{(2),\mathrm{L}}}{\partial t^2} &+ \gamma_{ii}^{\mathrm{L}} \frac{\partial \Delta P_i^{(2),\mathrm{L}}}{\partial t} - G_{i1i1}^{\mathrm{LL}} \frac{\partial^2 \Delta P_i^{(2),\mathrm{L}}}{\partial x_1^2} + K_{ii}^{\mathrm{LL}} \Delta P_i^{(2),\mathrm{L}} + C_{imn}^{\mathrm{LLL}} \Delta P_m^{(1),\mathrm{L}} \Delta P_n^{(1),\mathrm{L}} + C_{imn}^{\mathrm{LLe}} \Delta P_m^{(1),\mathrm{L}} \Delta P_n^{(1),\mathrm{e}} \\ &+ C_{imn}^{\mathrm{LeL}} \Delta P_m^{(1),\mathrm{e}} \Delta P_n^{(1),\mathrm{L}} + C_{imn}^{\mathrm{Lee}} \Delta P_m^{(1),\mathrm{e}} \Delta P_n^{(1),\mathrm{e}} = 0, \end{aligned} \tag{A3c}$$

$$\begin{aligned} \mu_{ii}^{\mathrm{e}} \frac{\partial^2 \Delta P_i^{(2),\mathrm{e}}}{\partial t^2} &+ \gamma_{ii}^{\mathrm{e}} \frac{\partial \Delta P_i^{(2),\mathrm{e}}}{\partial t} + K_{ii}^{\mathrm{ee}} \Delta P_i^{(2),\mathrm{e}} + C_{imn}^{\mathrm{eee}} \Delta P_m^{(1),\mathrm{e}} \Delta P_n^{(1),\mathrm{e}} + C_{imn}^{\mathrm{eLe}} \Delta P_m^{(1),\mathrm{L}} \Delta P_n^{(1),\mathrm{e}} + C_{imn}^{\mathrm{eeL}} \Delta P_m^{(1),\mathrm{e}} \Delta P_n^{(1),\mathrm{L}} \\ &+ C_{imn}^{\mathrm{eLL}} \Delta P_m^{(1),\mathrm{L}} \Delta P_n^{(1),\mathrm{L}} = 0, \end{aligned} \tag{A3d}$$

Here, $K_{ii}^{\mathrm{LL}}=\left.\frac{\partial^2 f^{\mathrm{CM}}}{\partial (P_i^{\mathrm{L}})^2}\right|_{P_i^{\mathrm{L}}=P_i^{\mathrm{L},0}}$ and $K_{ii}^{\mathrm{ee}}=\left.\frac{\partial^2 f^{\mathrm{CM}}}{\partial (P_i^{\mathrm{e}})^2}\right|_{P_i^{\mathrm{e}}=P_i^{\mathrm{e},0}}$ are the curvature of the free energy landscape at the initial equilibrium where the values of lattice polarization and electronic polarization are denoted as $P_i^{\mathrm{L},0}$ and $P_i^{\mathrm{e},0}$, respectively. $f^{\mathrm{CM}}$ is the chemo-mechanical free energy density of a single-domain ferroelectric layer (see Appendix B). The third-order tensor $C_{jmn}^{ABC}=\left.\frac{\partial^3 f^{\mathrm{CM}}}{\partial P_j^A \partial P_m^B \partial P_n^C}\right|_{\mathbf{P}=\mathbf{P}^0}$, with $A,B,C\in\{\mathrm{L},\mathrm{e}\}$, $j,m,n\in\{1,2,3\}$. Performing Fourier transform of Eq. (A3d) and retaining only the terms contributing to $\Delta P_i^{e,(2)}(\omega^+)$, Eq. (A3d) can be written into,

$$
\begin{aligned}
D_{ii}(\omega^+)\Delta P_i^{(2),\mathrm{e}}(\omega^+) &+ \frac{1}{2}C_{ijk}^{\mathrm{eLL}}\Delta P_j^{(1),\mathrm{L}}(\omega)\Delta P_k^{(1),\mathrm{L}}(\Omega) + \frac{1}{2}C_{ijk}^{\mathrm{eLe}}\Delta P_j^{(1),\mathrm{L}}(\omega)\Delta P_k^{(1),\mathrm{e}}(\Omega) + \frac{1}{2}C_{ijk}^{\mathrm{eeL}}\Delta P_j^{(1),\mathrm{e}}(\omega)\Delta P_k^{(1),\mathrm{L}}(\Omega) \\
&+ \frac{1}{2}C_{ijk}^{\mathrm{eee}}\Delta P_j^{(1),\mathrm{e}}(\omega)\Delta P_k^{(1),\mathrm{e}}(\Omega) = 0,
\end{aligned}
\tag{A4}
$$

where $D_{ii}(\omega^+) = \left(K_{ii}^{\mathrm{ee}} - \mu_{ii}^{\mathrm{e}}{\omega^+}^2 - \mathbf{i}\gamma_{ii}^{\mathrm{e}}\omega^+\right)$, the factor 1/2 appears because $\cos(\omega t)\cos(\Omega t)=(1/2)[\cos(\omega^+ t)+\cos(\omega^- t)]$. Since $\chi_{ii}^{(1),\mathrm{e}}(\omega^+) = \frac{1}{\kappa_0 D_{ii}(\omega^+)}$, $\Delta P_i^{(1),\mathrm{e}} = \kappa_0\chi_{ii}^{(1),\mathrm{e}}E_i$, $\Delta P_i^{(1),\mathrm{L}} = \kappa_0\chi_{ii}^{(1),\mathrm{L}}E_i$, Eq. (A4) can be further written into,

$$
\begin{aligned}
\Delta P_i^{(2),\mathrm{e}}(\omega^+) = -\frac{1}{2}\kappa_0^3\chi_{ii}^{(1),\mathrm{e}}(\omega^+)&\Big[C_{ijk}^{\mathrm{eLL}}\chi_{jj}^{(1),\mathrm{L}}(\omega)\chi_{kk}^{(1),\mathrm{L}}(\Omega) + C_{ijk}^{\mathrm{eLe}}\chi_{jj}^{(1),\mathrm{L}}(\omega)\chi_{kk}^{(1),\mathrm{e}}(\Omega) \\
&+ C_{ijk}^{\mathrm{eeL}}\chi_{jj}^{(1),\mathrm{e}}(\omega)\chi_{kk}^{(1),\mathrm{L}}(\Omega) \\
&+ C_{ijk}^{\mathrm{eee}}\chi_{jj}^{(1),\mathrm{e}}(\omega)\chi_{kk}^{(1),\mathrm{e}}(\Omega)\Big]E_j(\omega)E_k(\Omega), \quad \text{no summation over } i,j,k
\end{aligned}
\tag{A5}
$$

Substituting Eq. (A5) into Eq. (A2) yields the expression for $\chi_{ijk}^{(2),P^{\mathrm{e}}}(\omega^+;\omega,\Omega)$, i.e.,

$$
\begin{aligned}
\chi_{ijk}^{(2),P^{\mathrm{e}}}(\omega^+;\omega,\Omega) = -\frac{\kappa_0^2}{2}\chi_{ii}^{(1),\mathrm{e}}(\omega^+)&\big[C_{ijk}^{\mathrm{eLL}}\chi_{jj}^{(1),\mathrm{L}}(\omega)\chi_{kk}^{(1),\mathrm{L}}(\Omega) + C_{ijk}^{\mathrm{eLe}}\chi_{jj}^{(1),\mathrm{L}}(\omega)\chi_{kk}^{(1),\mathrm{e}}(\Omega) + C_{ijk}^{\mathrm{eeL}}\chi_{jj}^{(1),\mathrm{e}}(\omega)\chi_{kk}^{(1),\mathrm{L}}(\Omega) \\
&+ C_{ijk}^{\mathrm{eee}}\chi_{jj}^{(1),\mathrm{e}}(\omega)\chi_{kk}^{(1),\mathrm{e}}(\Omega)\big], \quad \text{no summation over } i,j,k
\end{aligned}
\tag{A6}
$$

Since the susceptibility of lattice polarization $\chi_{jj}^{(1),\mathrm{L}}(\omega)$ is negligible at the optical frequency $\omega$, Eq. (A6) can be simplified into,

$$
\chi_{ijk}^{(2),P^{\mathrm{e}}}(\omega^+;\omega,\Omega) = -\frac{\kappa_0^2}{2}\chi_{ii}^{(1),\mathrm{e}}(\omega^+)\chi_{jj}^{(1),\mathrm{e}}(\omega)\big[C_{ijk}^{\mathrm{eeL}}\chi_{kk}^{(1),\mathrm{L}}(\Omega) + C_{ijk}^{\mathrm{eee}}\chi_{kk}^{(1),\mathrm{e}}(\Omega)\big], \quad \text{no summation over } i,j,k \tag{A7}
$$

The lattice susceptibility $\chi^{(1),\mathrm{L}}$ in Eq. (9) is calculated by fixing the electronic polarization to its zero-field value, $\mathbf{P}^{\mathrm{e},0}= 0\ \mathrm{C/m^2}$. The electronic susceptibility $\chi^{(1),\mathrm{e}}$ in Eq. (9) is evaluated by fixing the lattice polarization $P_i^{\mathrm{L}}$ to its zero-field value $\mathbf{P}^0$, even though $P_i^{\mathrm{L}}$ should change dynamically under the dynamic modulation electric field. This approximation is reasonable when the amplitude of the modulation electric field is small. For example, under a dynamic modulation field with an amplitude of $E^0 = 0.1$ MV/m, a lattice susceptibility of $\left|\chi^{(1),\mathrm{L}}\right| \approx 10^4$ leads to an amplitude of lattice polarization oscillation of $\Delta P^{\mathrm{L}}=\kappa_0 E^0\left|\chi^{(1),\mathrm{L}}\right| \approx 0.01\ \mathrm{C/m^2}$. In this case, $P^{\mathrm{L}}$ oscillates between 0.25 and 0.27 $\mathrm{C/m^2}$ for an equilibrium polarization of $P^0=0.26\ \mathrm{C/m^2}$. $\chi^{(1),\mathrm{e}}$ can be expanded as, $\chi^{(1),\mathrm{e}} \approx \chi^{(1),\mathrm{e},0} + \frac{\partial\chi^{(1),\mathrm{e}}}{\partial P^{\mathrm{L}}}\Delta P^{\mathrm{L}}$, where $\chi^{(1),\mathrm{e},0}$ is the value calculated by fixing $P^{\mathrm{L}}$ to $P^0$; $\frac{\partial\chi^{(1),\mathrm{e}}}{\partial P^{\mathrm{L}}} = -\kappa_0\left(\chi^{(1),\mathrm{e}}\right)^2\frac{\partial^3 f^{\mathrm{CM}}}{\partial {P^{\mathrm{e}}}^2\partial P^{\mathrm{L}}} = -\kappa_0 C^{\mathrm{eeL}}\left(\chi^{(1),\mathrm{e}}\right)^2$. Taking representative values of $C^{\mathrm{eeL}} \approx 10^{10}\ \mathrm{Jm^3/C^3}$, and $\chi^{(1),\mathrm{e},0} \approx 5$, one can see that $\chi^{(1),\mathrm{e}}$ varies approximately between 4.98 and 5.02 within one full oscillation cycle of the modulation electric field. The deviation from $\chi^{(1),\mathrm{e},0}$ remains below 0.5%.

# Appendix B. Detailed expression of $f^{\mathrm{CM}}$ for $BaTiO_3$ and $LiNbO_3$

In the framework of the thermodynamic theory of optical properties [23], using the Gibbs free energy density under zero polarization ($P_i^{\mathrm{L}}=0$, $P_i^{\mathrm{e}}=0$), zero electric field, and zero stress as the reference, the total free energy of the ferroelectric material $F^{\mathrm{tot}}$ [36] is written as,

$$F^{\mathrm{tot}}\left(T, P_i^{\mathrm{L}}, \partial_j P_i^{\mathrm{e}}, \partial_j P_i^{\mathrm{L}}, P_i^{\mathrm{e}}, \varepsilon_{ij}, E_i\right) = \int \left[ f^{\mathrm{CM}}\left(T, P_i^{\mathrm{L}}, P_i^{\mathrm{e}}, \varepsilon_{ij}, E_i\right) + f^{\mathrm{grad}}\left(\partial_j P_i^{\mathrm{e}}, \partial_j P_i^{\mathrm{L}}\right) \right] dV, \quad \text{(B1)}$$

where $i, j$= 1, 2, 3 are indices defined in the crystal physics coordinate system, with $\partial_j P_i = \partial P_i / \partial x_j$. The gradient energy density $f^{\mathrm{grad}}\left(\partial_j P_i^{\mathrm{L}}\right)$ can be written as,

$$f^{\mathrm{grad}}\left(\partial_j P_i^{\mathrm{e}}, \partial_j P_i^{\mathrm{L}}\right) = \frac{1}{2} G_{ijkl}^{\mathrm{LL}} \frac{\partial P_i^{\mathrm{L}}}{\partial x_j} \frac{\partial P_k^{\mathrm{L}}}{\partial x_l} + \frac{1}{2} G_{ijkl}^{\mathrm{Le}} \frac{\partial P_i^{\mathrm{L}}}{\partial x_j} \frac{\partial P_k^{\mathrm{e}}}{\partial x_l} + \frac{1}{2} G_{ijkl}^{\mathrm{ee}} \frac{\partial P_i^{\mathrm{e}}}{\partial x_j} \frac{\partial P_k^{\mathrm{e}}}{\partial x_l}, \quad \text{(B2)}$$

where $G_{ijkl}^{\mathrm{LL}}$, $G_{ijkl}^{\mathrm{Le}}$, and $G_{ijkl}^{\mathrm{ee}}$ are the fourth-rank gradient coefficient tensors, whose symmetry properties are governed by the crystallographic point group of the non-polar reference phase [33,56]. In this work, we consider $G_{ijkl}^{\mathrm{Le}}=G_{ijkl}^{\mathrm{ee}}=0$ for simplicity. $f^{\mathrm{CM}}$ is the chemo-mechanical free energy density of a single-domain ferroelectric material, which can be written as,

$$f^{\mathrm{CM}}\left(T, P_i^{\mathrm{L}}, P_i^{\mathrm{e}}, \varepsilon_{ij}, E_i\right) = g_0(T) + f^{\mathrm{Landau}}\left(T, P_i^{\mathrm{L}}, P_i^{\mathrm{e}}\right) + f^{\mathrm{Elast}}\left(P_i^{\mathrm{L}}, P_i^{\mathrm{e}}, \varepsilon_{ij}\right) + f^{\mathrm{Elec}}\left(P_i^{\mathrm{L}}, P_i^{\mathrm{e}}, E_i\right), \quad \text{(B3)}$$

where $g_0(T)$ is the zero-field Gibbs free energy density of the unconstrained non-polar reference phase; $f^{\mathrm{Landau}}\left(T, P_i^{\mathrm{L}}, P_i^{\mathrm{e}}\right)$ is the Landau free energy density under zero stress field, which describes the change in the Gibbs free energy density associated with the emergence of nonzero lattice polarization $P_i^{\mathrm{L}}$ and electronic polarization $P_i^{\mathrm{e}}$. Based on [23], $f^{\mathrm{Landau}}\left(T, P_i^{\mathrm{L}}, P_i^{\mathrm{e}}\right)$ is written as the sum of three following energy densities,

$$f^{\mathrm{Landau,L}}\left(T, P_i^{\mathrm{L}}\right) = \alpha_{ij}^{LL}(T) P_i^{\mathrm{L}} P_j^{\mathrm{L}} + \alpha_{ijkl}^{\mathrm{LLLL}} P_i^{\mathrm{L}} P_j^{\mathrm{L}} P_k^{\mathrm{L}} P_l^{\mathrm{L}} + \ldots, \quad \text{(B4a)}$$

$$f^{\mathrm{Landau,e}}\left(T, P_i^{\mathrm{e}}\right) = \alpha_{ij}^{\mathrm{ee}}(T) P_i^{\mathrm{e}} P_j^{\mathrm{e}} + \alpha_{ijkl}^{\mathrm{eeee}} P_i^{\mathrm{e}} P_j^{\mathrm{e}} P_k^{\mathrm{e}} P_l^{\mathrm{e}} + \ldots, \quad \text{(B4b)}$$

$$f^{\mathrm{Landau,cp}}\left(P_i^{\mathrm{L}}, P_i^{\mathrm{e}}\right) = \alpha_{ij}^{\mathrm{Le}} P_i^{\mathrm{L}} P_j^{\mathrm{e}} + \alpha_{ijkl}^{\mathrm{LLLe}} P_i^{\mathrm{L}} P_j^{\mathrm{L}} P_k^{\mathrm{L}} P_l^{\mathrm{e}} + \alpha_{ijkl}^{\mathrm{LLee}} P_i^{\mathrm{L}} P_j^{\mathrm{L}} P_k^{\mathrm{e}} P_l^{\mathrm{e}} + \alpha_{ijkl}^{\mathrm{Leee}} P_i^{\mathrm{L}} P_j^{\mathrm{e}} P_k^{\mathrm{e}} P_l^{\mathrm{e}} + \ldots, \quad \text{(B4c)}$$

where $\alpha_{ij}^{\mathrm{LL}}$, $\alpha_{ij}^{\mathrm{ee}}$, $\alpha_{ij}^{\mathrm{Le}}$, $\alpha_{ijkl}^{\mathrm{LLLL}}$, $\alpha_{ijkl}^{\mathrm{LLLe}}$, $\alpha_{ijkl}^{\mathrm{LLee}}$, $\alpha_{ijkl}^{\mathrm{Leee}}$, $\alpha_{ijkl}^{\mathrm{eeee}}$ are the corresponding Landau coefficients, $f^{\mathrm{Landau}}\left(T, P_i^{\mathrm{L}}, P_i^{\mathrm{e}}\right)$. remains invariant under the symmetry operations of the crystal point group of the reference nonpolar phase, i.e.,

$$f^{\mathrm{Landau}}\left(T, P_1^{\mathrm{L}}, P_2^{\mathrm{L}}, P_3^{\mathrm{L}}, P_1^{\mathrm{e}}, P_2^{\mathrm{e}}, P_3^{\mathrm{e}}\right) = f^{\mathrm{Landau}}\left(T, P_1^{\mathrm{L}\prime}, P_2^{\mathrm{L}\prime}, P_3^{\mathrm{L}\prime}, P_1^{\mathrm{e}\prime}, P_2^{\mathrm{e}\prime}, P_3^{\mathrm{e}\prime}\right), \quad \text{(B5)}$$

where $P_1^{\mathrm{L}\prime}$, $P_2^{\mathrm{L}\prime}$, $P_3^{L\prime}$, $P_1^{\mathrm{e}\prime}$, $P_2^{\mathrm{e}\prime}$, $P_3^{\mathrm{e}\prime}$ are the lattice and electronic polarization components in the coordinate system ($x_1'$, $x_2'$, $x_3'$) transformed from the original crystal physics coordinate system ($x_1$, $x_2$, $x_3$) by applying a given symmetry operation. This symmetry invariance allows for identifying nonzero Landau coefficients. Details of symmetry validation are provided in Appendix F.

The elastic free energy density is calculated as $f^{\mathrm{Elast}}\left(P_i^{\mathrm{L}}, P_i^{\mathrm{e}}, \varepsilon_{ij}\right) = \frac{1}{2} c_{ijkl} e_{ij} e_{kl}$,where $c_{ijkl}$ is the zero-polarization elastic stiffness tensor that has the symmetry of the reference nonpolar phase [33,34], and the elastic strain $e_{ij} = \varepsilon_{ij} - \varepsilon_{ij}^0$. The eigenstrains are given as, $\varepsilon_{ij}^0 =$ $Q_{ijkl}^{\mathrm{LL}}P_k^{\mathrm{L}}P_l^{\mathrm{L}} + Q_{ijkl}^{\mathrm{ee}}P_k^{\mathrm{e}}P_l^{\mathrm{e}} \approx Q_{ijkl}^{\mathrm{LL}}P_k^{\mathrm{L}}P_l^{\mathrm{L}}$, where $Q_{ijkl}^{\mathrm{LL}}$ ($Q_{ijkl}^{\mathrm{ee}}$) are the electrostrictive coefficient tensors describing the coupling between $\varepsilon_{ij}^0$ and the lattice (electronic) polarization. Based on the definition in [23], $P_i^{\mathrm{e}}$ results from the displacement of Wannier centers (the centers of the charge of the electronic orbitals) from their zero-field equilibrium position, thus $P_i^{\mathrm{e}}$=0 under zero electric fields. In this regard, $P_i^e$ is essentially an electric-field-induced electronic polarization and expected to be much smaller than $P_i^L$ in ferroelectric materials. Therefore, we neglect the contribution of $Q_{ijkl}^{\mathrm{ee}}P_k^{\mathrm{e}}P_l^{\mathrm{e}}$ to $\varepsilon_{ij}^0$. The electrostatic energy density is calculated as $f^{\mathrm{Elec}}\left(P_i^{\mathrm{L}}, P_i^{\mathrm{e}}, E_i\right) = -\frac{1}{2}\kappa_0 E_i E_j - \left(P_i^{\mathrm{L}} + P_i^{\mathrm{e}}\right)E_i$, where the total electric field in the ferroelectric $E_i = E_i^{\mathrm{inc}} + E_i^{\mathrm{rad}} + E_i^{\mathrm{d}}$ is the sum of the incident (applied) electric field $E_i^{\mathrm{inc}}$, the radiation field $E_i^{\mathrm{rad}}$ arising from the oscillation of the polarization [55], and the depolarization field $E_i^{\mathrm{d}}$. The full expressions of $f^{\mathrm{Elast}}$, along with the $c_{ijkl}$ and $Q_{ijkl}^{\mathrm{LL}}$ of $BaTiO_3$ and $LiNbO_3$ are available in [41].

For BTO, the Landau coefficients ($\alpha_{ij}^{\mathrm{LL}}$, $\alpha_{ijkl}^{\mathrm{LLLL}}$,…) in $f^{\mathrm{Landau,L}}$ (Eq. (B4a)) are identical to the well-established Landau coefficients. Most of the Landau coefficients in $f^{\mathrm{Landau,e}}$ (Eq. (B4b)) and $f^{\mathrm{Landau,cp}}$ (Eq. (B4c)) have already been determined in [23], except for $\alpha_{1111}^{\mathrm{Leee}}$ and $\alpha_{1122}^{\mathrm{Leee}}$. Details of determining $\alpha_{1111}^{\mathrm{Leee}}$, $\alpha_{1122}^{\mathrm{Leee}}$, and other relevant parameters of BTO are provided in Appendix C. The gradient energy coefficients for $BaTiO_3$ are taken from [56]. Below, we first summarize the expanded expressions of $f^{\mathrm{grad}}$, $f^{\mathrm{Landau,L}}$, $f^{\mathrm{Landau,e}}$, and $f^{\mathrm{Landau,cp}}$, and then list the corresponding Landau coefficients and other relevant material parameters of $BaTiO_3$ in Table 1.

$$
\begin{aligned}
f^{\mathrm{grad}}\left(\partial_j P_i^{\mathrm{L}}\right) =\; & \frac{1}{2}G_{11}^{\mathrm{LL}}\left[\left(\partial_1 P_1^{\mathrm{L}}\right)^2 + \left(\partial_2 P_2^{\mathrm{L}}\right)^2 + \left(\partial_3 P_3^{\mathrm{L}}\right)^2\right] \\
& + G_{12}^{\mathrm{LL}}\left[\left(\partial_2 P_2^{\mathrm{L}}\right)\left(\partial_3 P_3^{\mathrm{L}}\right) + \left(\partial_1 P_1^{\mathrm{L}}\right)\left(\partial_3 P_3^{\mathrm{L}}\right) + \left(\partial_1 P_1^{\mathrm{L}}\right)\left(\partial_2 P_2^{\mathrm{L}}\right)\right] \\
& + \frac{1}{2}G_{44}^{\mathrm{LL}}\left[\left(\partial_2 P_3^{\mathrm{L}} + \partial_3 P_2^{\mathrm{L}}\right)^2 + \left(\partial_1 P_3^{\mathrm{L}} + \partial_3 P_1^{\mathrm{L}}\right)^2 + \left(\partial_1 P_2^{\mathrm{L}} + \partial_2 P_1^{\mathrm{L}}\right)^2\right] \\
& + \frac{1}{2}{G_{44}^{\mathrm{LL}}}'\left[\left(\partial_2 P_3^{\mathrm{L}} - \partial_3 P_2^{\mathrm{L}}\right)^2 + \left(\partial_1 P_3^{\mathrm{L}} - \partial_3 P_1^{\mathrm{L}}\right)^2 + \left(\partial_1 P_2^{\mathrm{L}} - \partial_2 P_1^{\mathrm{L}}\right)^2\right],
\end{aligned}
\tag{B6}
$$

$$
\begin{aligned}
& f^{\mathrm{Landau,L}}\left(T, P_i^{\mathrm{L}}\right) \\
& \quad = \alpha_{11}^{\mathrm{LL}}(T)[(P_1^{\mathrm{L}})^2 + (P_2^{\mathrm{L}})^2 + (P_3^{\mathrm{L}})^2] + \alpha_{1111}^{\mathrm{LLLL}}[(P_1^{\mathrm{L}})^4 + (P_2^{\mathrm{L}})^4 + (P_3^{\mathrm{L}})^4] \\
& \quad + \alpha_{1122}^{\mathrm{LLLL}}[(P_1^{\mathrm{L}})^2(P_2^{\mathrm{L}})^2 + (P_2^{\mathrm{L}})^2(P_3^{\mathrm{L}})^2 + (P_1^{\mathrm{L}})^2(P_3^{\mathrm{L}})^2] \\
& \quad + \alpha_{111111}^{\mathrm{LLLLLL}}[(P_1^{\mathrm{L}})^6 + (P_2^{\mathrm{L}})^6 + (P_3^{\mathrm{L}})^6] \\
& \quad + \alpha_{111122}^{\mathrm{LLLLLL}}[(P_1^{\mathrm{L}})^4((P_2^{\mathrm{L}})^2 + (P_3^{\mathrm{L}})^2) + (P_2^{\mathrm{L}})^4((P_1^{\mathrm{L}})^2 + (P_3^{\mathrm{L}})^2) \\
& \quad + (P_3^{\mathrm{L}})^4((P_1^{\mathrm{L}})^2 + (P_2^{\mathrm{L}})^2)] + \alpha_{112233}^{\mathrm{LLLLLL}}[(P_1^{\mathrm{L}})^2(P_2^{\mathrm{L}})^2(P_3^{\mathrm{L}})^2] \\
& \quad + \alpha_{11111111}^{\mathrm{LLLLLLLL}}[(P_1^{\mathrm{L}})^8 + (P_2^{\mathrm{L}})^8 + (P_3^{\mathrm{L}})^8] \\
& \quad + \alpha_{11111122}^{\mathrm{LLLLLLLL}}[(P_1^{\mathrm{L}})^6((P_2^{\mathrm{L}})^2 + (P_3^{\mathrm{L}})^2) + (P_2^{\mathrm{L}})^6((P_1^{\mathrm{L}})^2 + (P_3^{\mathrm{L}})^2) \\
& \quad + (P_3^{\mathrm{L}})^6((P_1^{\mathrm{L}})^2 + (P_2^{\mathrm{L}})^2)] \\
& \quad + \alpha_{11112222}^{\mathrm{LLLLLLLL}}[(P_1^{\mathrm{L}})^4(P_2^{\mathrm{L}})^4 + (P_2^{\mathrm{L}})^4(P_3^{\mathrm{L}})^4 + (P_1^{\mathrm{L}})^4(P_3^{\mathrm{L}})^4] \\
& \quad + \alpha_{11112233}^{\mathrm{LLLLLLLL}}[(P_1^{\mathrm{L}})^4(P_2^{\mathrm{L}})^2(P_3^{\mathrm{L}})^2 + (P_2^{\mathrm{L}})^4(P_1^{\mathrm{L}})^2(P_3^{\mathrm{L}})^2 \\
& \quad + (P_3^{\mathrm{L}})^4(P_1^{\mathrm{L}})^2(P_2^{\mathrm{L}})^2],
\end{aligned}
\tag{B7}
$$

$$
\begin{aligned}
f^{\text{Landau,e}}&(T, P_i^{\text{e}}) \\
&= \alpha_{11}^{\text{ee}}(T)[(P_1^{\text{e}})^2 + (P_2^{\text{e}})^2 + (P_3^{\text{e}})^2] + \alpha_{1111}^{\text{eeee}}[(P_1^{\text{e}})^4 + (P_2^{\text{e}})^4 + (P_3^{\text{e}})^4] \\
&+ \alpha_{1122}^{\text{eeee}}[(P_1^{\text{e}})^2(P_2^{\text{e}})^2 + (P_2^{\text{e}})^2(P_3^{\text{e}})^2 \\
&+ (P_1^{\text{e}})^2(P_3^{\text{e}})^2],
\end{aligned}
\tag{B8}
$$

$$
\begin{aligned}
f^{\text{Landau,cp}}&\left(P_i^{\text{L}}, P_i^{\text{e}}\right) \\
&= \alpha_{11}^{\text{Le}}[(P_1^{\text{L}})(P_1^{\text{e}}) + (P_2^{\text{L}})(P_2^{\text{e}}) + (P_3^{\text{L}})(P_3^{\text{e}})] \\
&+ \alpha_{1111}^{\text{Leee}}[(P_1^{\text{L}})(P_1^{\text{e}})^3 + (P_2^{\text{L}})(P_2^{\text{e}})^3 + (P_3^{\text{L}})(P_3^{\text{e}})^3] \\
&+ \alpha_{1122}^{\text{Leee}}[(P_1^{\text{L}})(P_1^{\text{e}})((P_2^{\text{e}})^2 + (P_3^{\text{e}})^2) + (P_2^{\text{L}})(P_2^{\text{e}})((P_1^{\text{e}})^2 + (P_3^{\text{e}})^2) \\
&+ (P_3^{\text{L}})(P_3^{\text{e}})((P_1^{\text{e}})^2 + (P_2^{\text{e}})^2)] + \alpha_{1111}^{\text{LLee}}[(P_1^{\text{L}})^2(P_1^{\text{e}})^2 + (P_2^{\text{L}})^2(P_2^{\text{e}})^2 + (P_3^{\text{L}})^2(P_3^{\text{e}})^2] \\
&+ \alpha_{1122}^{\text{LLee}}[(P_1^{\text{L}})^2((P_2^{\text{e}})^2 + (P_3^{\text{e}})^2) + (P_2^{\text{L}})^2((P_1^{\text{e}})^2 + (P_3^{\text{e}})^2) \\
&+ (P_3^{\text{L}})^2((P_1^{\text{e}})^2 + (P_2^{\text{e}})^2)] \\
&+ \alpha_{1212}^{\text{LLee}}[(P_1^{\text{L}})(P_2^{\text{L}})(P_1^{\text{e}})(P_2^{\text{e}}) + (P_2^{\text{L}})(P_3^{\text{L}})(P_2^{\text{e}})(P_3^{\text{e}}) + (P_1^{\text{L}})(P_3^{\text{L}})(P_1^{\text{e}})(P_3^{\text{e}})] \\
&+ \alpha_{1111}^{\text{LLLe}}[(P_1^{\text{L}})^3(P_1^{\text{e}}) + (P_2^{\text{L}})^3(P_2^{\text{e}}) + (P_3^{\text{L}})^3(P_3^{\text{e}})] \\
&+ \alpha_{1122}^{\text{LLLe}}\Big[(P_1^{\text{L}})(P_1^{\text{e}})((P_2^{\text{L}})^2 + (P_3^{\text{L}})^2) + (P_2^{\text{L}})(P_2^{\text{e}})\Big((P_1^{\text{L}})(P_1^{\text{e}}) + (P_3^{\text{L}})(P_3^{\text{e}})\Big) \\
&+ (P_3^{\text{L}})(P_3^{\text{e}})\Big((P_1^{\text{L}})(P_1^{\text{e}}) \\
&+ (P_2^{\text{L}})(P_2^{\text{e}})\Big)\Big],
\end{aligned}
\tag{B9}
$$

**Table 1**. List of the coefficients of the $BaTiO_3$

| Coefficients | Symbol | Value |
| --- | --- | --- |
| Lattice-polarization-related Landau coefficients | $\alpha_{11}^{\text{LL}}(T)$ ($\text{N m}^2\ \text{C}^{-2}$) | $4.124×10^5$ (T-388.15) (T in K) [57] |
| | $\alpha_{1111}^{\text{LLLL}}$, $\alpha_{1122}^{\text{LLLL}}$ ($\text{N m}^6\ \text{C}^{-4}$) | $-2.097×10^8$, $7.974×10^8$ [57] |
| | $\alpha_{111111}^{\text{LLLLLL}}$, $\alpha_{111122}^{\text{LLLLLL}}$, $\alpha_{112233}^{\text{LLLLLL}}$ ($\text{N m}^{10}\ \text{C}^{-6}$) | $1.294×10^9$, $-1.950×10^9$, $-2.500×10^9$ [57] |
| | $\alpha_{11111111}^{\text{LLLLLLLL}}$, $\alpha_{11111122}^{\text{LLLLLLLL}}$, $\alpha_{11112222}^{\text{LLLLLLLL}}$, $\alpha_{11112233}^{\text{LLLLLLLL}}$ ($\text{N m}^{14}\ \text{C}^{-8}$) | $3.863×10^{10}$, $2.529×10^{10}$, $1.637×10^{10}$, $1.367×10^{10}$ [57] |
| Electronic-polarization-related Landau coefficients | $\alpha_{11}^{\text{ee}}(T)$ ($\text{N m}^2\ \text{C}^{-2}$) | $1.298×10^{10}+7.99×10^5 T$ ($T$ in K) [23] |
| | $\alpha_{1111}^{\text{eeee}}$, $\alpha_{1122}^{\text{eeee}}$ ($\text{N m}^6\ \text{C}^{-4}$) | 0, 0 [a)] |
| Electronic-Lattice-polarization-coupling-related Landau coefficients | $\alpha_{11}^{\text{Le}}$ ($\text{N m}^2\ \text{C}^{-2}$) | 0 |
| | $\alpha_{1111}^{\text{Leee}}$, $\alpha_{1122}^{\text{Leee}}$ ($\text{N m}^6\ \text{C}^{-4}$) | $0.257×10^{10}$, $1.041×10^{10}$ [b)] |
| | $\alpha_{1111}^{\text{LLee}}$, $\alpha_{1122}^{\text{LLee}}$ ($\text{N m}^6\ \text{C}^{-4}$) | $1.045×10^{10}$, $0.141×10^{10}$ [23] |
| | $\alpha_{1212}^{\text{LLee}}$ ($\text{N m}^6\ \text{C}^{-4}$) | $2.903×10^{10}$ [23] |
| | $\alpha_{1111}^{\text{LLLe}}$, $\alpha_{1122}^{\text{LLLe}}$ ($\text{N m}^6\ \text{C}^{-4}$) | 0, 0 |
| Elastic stiffness coefficients | $\begin{pmatrix} c_{11} & c_{12} & c_{12} & 0 & 0 & 0 \\ c_{12} & c_{11} & c_{12} & 0 & 0 & 0 \\ c_{12} & c_{12} & c_{11} & 0 & 0 & 0 \\ 0 & 0 & 0 & c_{44} & 0 & 0 \\ 0 & 0 & 0 & 0 & c_{44} & 0 \\ 0 & 0 & 0 & 0 & 0 & c_{44} \end{pmatrix}$ (GPa) | $\begin{pmatrix} 178 & 96.4 & 96.4 & 0 & 0 & 0 \\ 96.4 & 178 & 96.4 & 0 & 0 & 0 \\ 96.4 & 96.4 & 178 & 0 & 0 & 0 \\ 0 & 0 & 0 & 122 & 0 & 0 \\ 0 & 0 & 0 & 0 & 122 & 0 \\ 0 & 0 & 0 & 0 & 0 & 122 \end{pmatrix}$ [57] |
| Electrostrictive coefficients | $\begin{pmatrix} Q_{11}^{\text{LL}} & Q_{12}^{\text{LL}} & Q_{12}^{\text{LL}} & 0 & 0 & 0 \\ Q_{12}^{\text{LL}} & Q_{11}^{\text{LL}} & Q_{12}^{\text{LL}} & 0 & 0 & 0 \\ Q_{12}^{\text{LL}} & Q_{12}^{\text{LL}} & Q_{11}^{\text{LL}} & 0 & 0 & 0 \\ 0 & 0 & 0 & Q_{44}^{\text{LL}} & 0 & 0 \\ 0 & 0 & 0 & 0 & Q_{44}^{\text{LL}} & 0 \\ 0 & 0 & 0 & 0 & 0 & Q_{44}^{\text{LL}} \end{pmatrix}$ | $\begin{pmatrix} 10 & -3.4 & -3.4 & 0 & 0 & 0 \\ -3.4 & 10 & -3.4 & 0 & 0 & 0 \\ -3.4 & -3.4 & 10 & 0 & 0 & 0 \\ 0 & 0 & 0 & 2.7 & 0 & 0 \\ 0 & 0 & 0 & 0 & 2.7 & 0 \\ 0 & 0 & 0 & 0 & 0 & 2.7 \end{pmatrix}$ [57] |
| | ($\times 10^{-2}$ $m^4/C^2$) | |
| Mass coefficients of lattice polarization | $\mu_{11}^{\mathrm{L}}, \mu_{22}^{\mathrm{L}}, \mu_{33}^{\mathrm{L}}$ ($J \cdot m \cdot s^2 \cdot C^{-2}$) | $1.15\times10^{-18}$, $1.15\times10^{-18}$, $8.00 \times10^{-19}$ [c] |
| Mass coefficients of electronic polarization [a] | $\mu_{11}^{\mathrm{e}}, \mu_{22}^{\mathrm{e}}, \mu_{33}^{\mathrm{e}}$ ($J \cdot m \cdot s^2 \cdot C^{-2}$) | $3.26\times10^{-22}$, $3.26\times10^{-22}$, $3.64\times10^{-22}$ [d] |
| Damping coefficients of lattice polarization | $\gamma_{11}^{\mathrm{L}}, \gamma_{22}^{\mathrm{L}}, \gamma_{33}^{\mathrm{L}}$ ($\Omega \cdot m$) | parametric study [e] |
| Damping coefficient of electronic polarization [a] | $\gamma_{11}^{\mathrm{e}}, \gamma_{22}^{\mathrm{e}}, \gamma_{33}^{\mathrm{e}}$ ($\Omega \cdot m$) | $2.65\times10^{-9}$, $2.65\times10^{-9}$, $1.0\times10^{-8}$ [f] |
| Gradient energy coefficients | $G_{11}^{\mathrm{LL}}, G_{12}^{\mathrm{LL}}, G_{44}^{\mathrm{LL}}, G_{44}^{\mathrm{LL}\prime}$ ($J \cdot m^3 \cdot C^{-2}$) | $51\times10^{-11}$, $-2\times10^{-11}$, $2\times10^{-11}$, 0 [56] |
| Elastic damping coefficient | $\beta$ (s) | parametric study [e] |
| Mass density | $\rho$ ($kg/m^3$) | 6020 |

[a] Values are set to zero because the experimental data of relevant optical properties are not available.

[b] Determined based on the experimentally measured optical SHG susceptibility (see Appendix C3).

[c] These values are determined based on the frequencies of the lowest-frequency $A_1$ and E mode TO phonons experimentally measured at room temperature in tetragonal bulk BTO crystals (see Appendix C2).

[d] Determined mainly based on the optical refractive indices of tetragonal bulk BTO crystals (see Appendix C3).

[e] The polarization and elastic damping coefficients in the present model are phenomenological and may vary from sample to sample.

[f] These are values used in the present calculation. They depend on crystal symmetry and would likewise vary from sample to sample.

For $LiNbO_3$, the point group of the reference nonpolar phase is $\bar{3}m$. Accordingly, the symmetry-invariant $f^{\mathrm{grad}}$, sixth-order $f^{\mathrm{Landau,L}}$, fourth-order $f^{\mathrm{Landau,e}}$, and fourth-order $f^{\mathrm{Landau,cp}}$ are written as,

$$
\begin{aligned}
f^{\mathrm{grad}}\left(\partial_j P_i^{\mathrm{L}}\right) = {} & \frac{1}{2} G_{11}^{\mathrm{LL}} \left[ \left(\partial_1 P_1^{\mathrm{L}}\right)^2 + \left(\partial_2 P_2^{\mathrm{L}}\right)^2 \right] + \frac{1}{2} G_{33}^{\mathrm{LL}} \left[ \left(\partial_3 P_3^{\mathrm{L}}\right)^2 \right] + G_{12}^{\mathrm{LL}} \left[ \left(\partial_1 P_1^{\mathrm{L}}\right)\left(\partial_2 P_2^{\mathrm{L}}\right) \right] \\
& + G_{13}^{\mathrm{LL}} \left[ \left(\partial_2 P_2^{\mathrm{L}}\right)\left(\partial_3 P_3^{\mathrm{L}}\right) + \left(\partial_1 P_1^{\mathrm{L}}\right)\left(\partial_3 P_3^{\mathrm{L}}\right) \right] \\
& + \frac{1}{2} G_{44}^{\mathrm{LL}} \left[ \left(\partial_2 P_3^{\mathrm{L}} + \partial_3 P_2^{\mathrm{L}}\right)^2 + \left(\partial_1 P_3^{\mathrm{L}} + \partial_3 P_1^{\mathrm{L}}\right)^2 \right] \\
& + \frac{1}{2} G_{14}^{\mathrm{LL}} \left[ \left(\partial_1 P_1^{\mathrm{L}} - \partial_2 P_2^{\mathrm{L}}\right)\left(\partial_2 P_3^{\mathrm{L}} + \partial_3 P_2^{\mathrm{L}}\right) + \left(\partial_1 P_3^{\mathrm{L}} + \partial_3 P_1^{\mathrm{L}}\right)\left(\partial_1 P_2^{\mathrm{L}} + \partial_2 P_1^{\mathrm{L}}\right) \right] \\
& + \frac{1}{2} \left( \frac{G_{11}^{\mathrm{LL}} - G_{12}^{\mathrm{LL}}}{2} \right) \left[ \left(\partial_1 P_2^{\mathrm{L}} + \partial_2 P_1^{\mathrm{L}}\right)^2 \right] \\
& + \frac{1}{2} G_{44}^{\mathrm{LL}\prime} \left[ \left(\partial_2 P_3^{\mathrm{L}} - \partial_3 P_2^{\mathrm{L}}\right)^2 + \left(\partial_1 P_3^{\mathrm{L}} - \partial_3 P_1^{\mathrm{L}}\right)^2 \right] + \frac{1}{2} G_{66}^{\mathrm{LL}\prime} \left[ \left(\partial_1 P_2^{\mathrm{L}} - \partial_2 P_1^{\mathrm{L}}\right)^2 \right] \\
& + \tilde{G}_{14}^{\mathrm{LL}} \left[ \left(\partial_1 P_1^{\mathrm{L}} - \partial_2 P_2^{\mathrm{L}}\right)\left(\partial_2 P_3^{\mathrm{L}} - \partial_3 P_2^{\mathrm{L}}\right) + \left(\partial_1 P_2^{\mathrm{L}} + \partial_2 P_1^{\mathrm{L}}\right)\left(\partial_1 P_3^{\mathrm{L}} - \partial_3 P_1^{\mathrm{L}}\right) \right] \\
& + \tilde{G}_{44}^{\mathrm{LL}} \left[ \left(\partial_2 P_3^{\mathrm{L}} + \partial_3 P_2^{\mathrm{L}}\right)\left(\partial_2 P_3^{\mathrm{L}} - \partial_3 P_2^{\mathrm{L}}\right) + \left(\partial_1 P_3^{\mathrm{L}} + \partial_3 P_1^{\mathrm{L}}\right)\left(\partial_1 P_3^{\mathrm{L}} - \partial_3 P_1^{\mathrm{L}}\right) \right],
\end{aligned}
\tag{B10}
$$

If omitting $P_1^{\mathrm{L}}$ and $P_2^{\mathrm{L}}$, which are smaller than $P_3^{\mathrm{L}}$, Eq. (B10) reduces to,

$$
\begin{aligned}
f^{\mathrm{grad}}\left(\partial_j P_i^{\mathrm{L}}\right) = {} & \frac{1}{2} G_{11}^{\mathrm{LL}} \left[ \left(\partial_1 P_1^{\mathrm{L}}\right)^2 + \left(\partial_2 P_2^{\mathrm{L}}\right)^2 \right] + \frac{1}{2} G_{33}^{\mathrm{LL}} \left[ \left(\partial_3 P_3^{\mathrm{L}}\right)^2 \right] \\
& + \frac{1}{2} G_{44}^{\mathrm{LL}} \left[ \left(\partial_2 P_3^{\mathrm{L}}\right)^2 + \left(\partial_1 P_3^{\mathrm{L}}\right)^2 \right],
\end{aligned}
\tag{B11}
$$

$$
\begin{aligned}
& f^{\mathrm{Landau,L}}\left(T, P_i^{\mathrm{L}}\right) \\
& = \alpha_{11}^{\mathrm{LL}} [(P_1^{\mathrm{L}})^2 + (P_2^{\mathrm{L}})^2] + \alpha_{33}^{\mathrm{LL}}(T) [(P_3^{\mathrm{L}})^2] + \alpha_{1111}^{\mathrm{LLLL}} [((P_1^{\mathrm{L}})^2 + (P_2^{\mathrm{L}})^2)^2] \\
& + \alpha_{1133}^{\mathrm{LLLL}} [((P_1^{\mathrm{L}})^2 + (P_2^{\mathrm{L}})^2)(P_3^{\mathrm{L}})^2] + \alpha_{2233}^{\mathrm{LLLL}} (P_3^{\mathrm{L}}) [(P_2^{\mathrm{L}})^3 - 3(P_1^{\mathrm{L}})^2 (P_2^{\mathrm{L}})] + \alpha_{3333}^{\mathrm{LLLL}} [(P_3^{\mathrm{L}})^4] \\
& + \alpha_{333333}^{\mathrm{LLLLLL}} [(P_3^{\mathrm{L}})^6],
\end{aligned}
\tag{B12}
$$

$$
\begin{aligned}
& f^{\mathrm{Landau,e}}(T, P_i^{\mathrm{e}}) \\
&= \alpha_{11}^{\mathrm{ee}}(T)[(P_1^{\mathrm{e}})^2 + (P_2^{\mathrm{e}})^2] + \alpha_{33}^{\mathrm{ee}}(T)[(P_3^{\mathrm{e}})^2] + \alpha_{1111}^{\mathrm{eeee}}[((P_1^{\mathrm{e}})^2 + (P_2^{\mathrm{e}})^2)^2] \\
&+ \alpha_{1133}^{\mathrm{eeee}}[((P_1^{\mathrm{e}})^2 + (P_2^{\mathrm{e}})^2)(P_3^{\mathrm{e}})^2] + \alpha_{2233}^{\mathrm{eeee}}(P_3^{\mathrm{e}})[(P_2^{\mathrm{e}})^3 - 3(P_1^{\mathrm{e}})^2(P_2^{\mathrm{e}})] \\
&+ \alpha_{3333}^{\mathrm{eeee}}[(P_3^{\mathrm{e}})^4],
\end{aligned}
\tag{B13}
$$

$$
\begin{aligned}
& f^{\mathrm{Landau,cp}}\left(P_i^{\mathrm{L}}, P_i^{\mathrm{e}}\right) \\
&= \alpha_{11}^{\mathrm{Le}}[(P_1^{\mathrm{L}})(P_1^{\mathrm{e}}) + (P_2^{\mathrm{L}})(P_2^{\mathrm{e}})] + \alpha_{33}^{\mathrm{Le}}(P_3^{\mathrm{L}})(P_3^{\mathrm{e}}) + \alpha_{1111}^{\mathrm{Leee}}[(P_1^{\mathrm{L}})(P_1^{\mathrm{e}}) + (P_2^{\mathrm{L}})(P_2^{\mathrm{e}})][(P_1^{\mathrm{e}})^2 + (P_2^{\mathrm{e}})^2] \\
&+ \alpha_{1133}^{\mathrm{Leee}}[(P_1^{\mathrm{L}})(P_1^{\mathrm{e}}) + (P_2^{\mathrm{L}})(P_2^{\mathrm{e}})](P_3^{\mathrm{e}})^2 + \alpha_{2113}^{\mathrm{Leee}}(P_3^{\mathrm{e}})[(P_2^{\mathrm{L}})(P_1^{\mathrm{e}})^2 - (P_2^{\mathrm{L}})(P_2^{\mathrm{e}})^2 + 2(P_1^{\mathrm{L}})(P_1^{\mathrm{e}})(P_2^{\mathrm{e}})] \\
&+ \alpha_{3311}^{\mathrm{Leee}}[(P_1^{\mathrm{e}})^2 + (P_2^{\mathrm{e}})^2](P_3^{\mathrm{L}})(P_3^{\mathrm{e}}) + \alpha_{3222}^{\mathrm{Leee}}(P_3^{\mathrm{L}})[(P_2^{\mathrm{e}})^3 - 3(P_1^{\mathrm{e}})^2(P_2^{\mathrm{e}})] + \alpha_{3333}^{\mathrm{Leee}}(P_3^{\mathrm{e}})^3(P_3^{\mathrm{L}}) \\
&+ \alpha_{1111}^{\mathrm{LLee,1}}[(P_1^{\mathrm{L}})(P_1^{\mathrm{e}}) + (P_2^{\mathrm{L}})(P_2^{\mathrm{e}})]^2 + \alpha_{1111}^{\mathrm{LLee,2}}[(P_1^{\mathrm{L}})^2 + (P_2^{\mathrm{L}})^2][(P_1^{\mathrm{e}})^2 + (P_2^{\mathrm{e}})^2] \\
&+ \alpha_{1313}^{\mathrm{LLee}}[(P_1^{\mathrm{L}})(P_1^{\mathrm{e}}) + (P_2^{\mathrm{L}})(P_2^{\mathrm{e}})](P_3^{\mathrm{L}})(P_3^{\mathrm{e}}) + \alpha_{1133}^{\mathrm{LLee}}[(P_1^{\mathrm{L}})^2 + (P_2^{\mathrm{L}})^2](P_3^{\mathrm{e}})^2 \\
&+ \alpha_{1123}^{\mathrm{LLee}}(P_3^{\mathrm{e}})[(P_2^{\mathrm{e}})(P_1^{\mathrm{L}})^2 - (P_2^{\mathrm{e}})(P_2^{\mathrm{L}})^2 + 2(P_1^{\mathrm{e}})(P_1^{\mathrm{L}})(P_2^{\mathrm{L}})] \\
&+ \alpha_{2311}^{\mathrm{LLee}}(P_3^{\mathrm{L}})[(P_2^{\mathrm{L}})(P_1^{\mathrm{e}})^2 - (P_2^{\mathrm{L}})(P_2^{\mathrm{e}})^2 + 2(P_1^{\mathrm{L}})(P_1^{\mathrm{e}})(P_2^{\mathrm{e}})] + \alpha_{3311}^{\mathrm{LLee}}[(P_1^{\mathrm{e}})^2 + (P_2^{\mathrm{e}})^2](P_3^{\mathrm{L}})^2 \\
&+ \alpha_{3333}^{\mathrm{LLee}}[(P_3^{\mathrm{L}})(P_1^{\mathrm{e}})]^2 + \alpha_{1111}^{\mathrm{LLLe}}[(P_1^{\mathrm{L}})(P_1^{\mathrm{e}}) + (P_2^{\mathrm{L}})(P_2^{\mathrm{e}})][(P_1^{\mathrm{L}})^2 + (P_2^{\mathrm{L}})^2] \\
&+ \alpha_{1322}^{\mathrm{LLLe}}(P_3^{\mathrm{L}})[(P_2^{\mathrm{e}})(P_1^{\mathrm{L}})^2 - (P_2^{\mathrm{e}})(P_2^{\mathrm{L}})^2 + 2(P_1^{\mathrm{e}})(P_1^{\mathrm{L}})(P_2^{\mathrm{L}})] + \alpha_{3311}^{\mathrm{LLLe}}[(P_1^{\mathrm{L}})(P_1^{\mathrm{e}}) + (P_2^{\mathrm{L}})(P_2^{\mathrm{e}})](P_3^{\mathrm{L}})^2 \\
&+ \alpha_{1133}^{\mathrm{LLLe}}[(P_1^{\mathrm{L}})^2 + (P_2^{\mathrm{L}})^2](P_3^{\mathrm{L}})(P_3^{\mathrm{e}}) + \alpha_{2223}^{\mathrm{LLLe}}(P_3^{\mathrm{e}})[(P_2^{\mathrm{L}})^3 - 3(P_1^{\mathrm{L}})^2(P_2^{\mathrm{L}})] \\
&+ \alpha_{3333}^{\mathrm{LLLe}}(P_3^{\mathrm{L}})^3(P_3^{\mathrm{e}})
\end{aligned}
\tag{B14}
$$

The symmetry validation of $f^{\mathrm{grad}}$, $f^{\mathrm{Landau,L}}$, $f^{\mathrm{Landau,e}}$, and $f^{\mathrm{Landau,cp}}$ is described in Appendix F. The Landau coefficients in $f^{\mathrm{Landau,L}}$ are taken from [41]. $f^{\mathrm{Landau,e}}$ in Eq. (B13) and $f^{\mathrm{Landau,cp}}$ in Eq. (B14) both contain terms that are necessary to ensure that the resulting nonlinear optical property tensor (e.g., the SHG $\chi^{(2)}$ tensor) is consistent with the crystal symmetry of LNO, yet those terms were omitted in [23] which is focused on linear optical properties. Therefore, we determine the Landau coefficients in $f^{\mathrm{Landau,e}}$ and $f^{\mathrm{Landau,cp}}$ based on an updated set of experimental data we collected (details are provided in Appendix C3).

**Table 2**. List of the coefficients of the $LiNbO_3$

| Coefficients | Symbol | Value |
|---|---|---|
| Lattice-polarization-related Landau coefficients | $\alpha_{11}^{\mathrm{LL}}$ (N $m^2$ $C^{-2}$) | $3.224 \times 10^8$ [41] |
| | $\alpha_{33}^{\mathrm{LL}}(T)$ (N $m^2$ $C^{-2}$) | $1.174 \times 10^8 \ (\coth\left(\frac{198.44}{T}\right) - \coth\left(\frac{198.44}{1420.73}\right))$ (T in K) [41] |
| | $\alpha_{1111}^{\mathrm{LLLL}}$, $\alpha_{2233}^{\mathrm{LLLL}}$ (N $m^6$ $C^{-4}$) | 0, 0 [a)] |
| | $\alpha_{1133}^{\mathrm{LLLL}}$, $\alpha_{3333}^{\mathrm{LLLL}}$ (N $m^6$ $C^{-4}$) | $5.804 \times 10^8$, $2.421 \times 10^8$ [41] |
| | $\alpha_{333333}^{\mathrm{LLLLLL}}$ (N $m^{10}$ $C^{-6}$) | $3.392 \times 10^8$ [41] |
| Electronic-polarization-related Landau coefficients [a)] | $\alpha_{11}^{\mathrm{ee}}(T)$ (N $m^2$ $C^{-2}$) | $1.076 \times 10^{10} + 1.620 \times 10^6 T$ ($T$ in K) |
| | $\alpha_{33}^{\mathrm{ee}}(T)$ (N $m^2$ $C^{-2}$) | $1.148 \times 10^{10} + 1.268 \times 10^6 T$ ($T$ in K) |
| | $\alpha_{1111}^{\mathrm{eeee}}$, $\alpha_{1133}^{\mathrm{eeee}}$, $\alpha_{3333}^{\mathrm{eeee}}$, $\alpha_{2233}^{\mathrm{eeee}}$ (N $m^6$ $C^{-4}$) | 0, 0, 0, 0 [a)] |
| Electronic-Lattice-polarization-coupling-related Landau coefficients [a)] | $\alpha_{11}^{\mathrm{Le}}$, $\alpha_{33}^{\mathrm{Le}}$ (N $m^2$ $C^{-2}$) | 0, 0 |
| | $\alpha_{1111}^{\mathrm{Leee}}$, $\alpha_{1133}^{\mathrm{Leee}}$, $\alpha_{2113}^{\mathrm{Leee}}$ (N $m^6$ $C^{-4}$) | 0, 0, 0 [a)] |
| | $\alpha_{3311}^{\mathrm{Leee}}$, $\alpha_{3333}^{\mathrm{Leee}}$, $\alpha_{3222}^{\mathrm{Leee}}$ (N $m^6$ $C^{-4}$) | $0.1786 \times 10^{10}$, $0.6611 \times 10^{10}$, $-0.03920 \times 10^{10}$ |
| | $\alpha_{1111}^{\mathrm{LLee,1}}$, $\alpha_{1111}^{\mathrm{LLee,2}}$, $\alpha_{1313}^{\mathrm{LLee}}$, $\alpha_{1133}^{\mathrm{LLee}}$, $\alpha_{1123}^{\mathrm{LLee}}$ (N $m^6$ $C^{-4}$) | 0, 0, $0.905 \times 10^{10}$, 0, 0 [a)] |
| | $\alpha_{3311}^{\mathrm{LLee}}$, $\alpha_{3333}^{\mathrm{LLee}}$, $\alpha_{2311}^{\mathrm{LLee}}$ (N $m^6$ $C^{-4}$) | $0.6332 \times 10^{10}$, $0.7918 \times 10^{10}$, $-0.0854 \times 10^{10}$ |
| | $\alpha_{1111}^{\mathrm{LLLe}}$, $\alpha_{3311}^{\mathrm{LLLe}}$, $\alpha_{1133}^{\mathrm{LLLe}}$, $\alpha_{3333}^{\mathrm{LLLe}}$, $\alpha_{1322}^{\mathrm{LLLe}}$, $\alpha_{2223}^{\mathrm{LLLe}}$ | 0, 0, 0 ,0, 0, 0 |
| | (N $m^6$ $C^{-4}$) | |
| Elastic stiffness coefficients | $\begin{pmatrix} c_{11} & c_{12} & c_{13} & c_{14} & 0 & 0 \\ c_{12} & c_{11} & c_{13} & -c_{14} & 0 & 0 \\ c_{13} & c_{13} & c_{33} & 0 & 0 & 0 \\ c_{14} & -c_{14} & 0 & c_{44} & 0 & 0 \\ 0 & 0 & 0 & 0 & c_{44} & c_{14} \\ 0 & 0 & 0 & 0 & c_{14} & c_{66} = \frac{1}{2}(c_{11} - c_{12}) \end{pmatrix}$ <br> (GPa) | $\begin{pmatrix} 198.86 & 54.67 & 67.26 & 7.83 & 0 & 0 \\ 54.67 & 198.86 & 67.26 & -7.83 & 0 & 0 \\ 67.26 & 67.26 & 233.7 & 0 & 0 & 0 \\ 7.83 & -7.83 & 0 & 59.85 & 0 & 0 \\ 0 & 0 & 0 & 0 & 59.85 & 7.83 \\ 0 & 0 & 0 & 0 & 7.83 & 72.095 \end{pmatrix}$ <br> [58] |
| Electrostrictive coefficients | $\begin{pmatrix} Q_{11}^{\mathrm{LL}} & Q_{12}^{\mathrm{LL}} & Q_{13}^{\mathrm{LL}} & Q_{14}^{\mathrm{LL}} & 0 & 0 \\ Q_{12}^{\mathrm{LL}} & Q_{11}^{\mathrm{LL}} & Q_{13}^{\mathrm{LL}} & -Q_{14}^{\mathrm{LL}} & 0 & 0 \\ Q_{31}^{\mathrm{LL}} & Q_{31}^{\mathrm{LL}} & Q_{33}^{\mathrm{LL}} & 0 & 0 & 0 \\ Q_{41}^{\mathrm{LL}} & -Q_{41}^{\mathrm{LL}} & 0 & Q_{44}^{\mathrm{LL}} & 0 & 0 \\ 0 & 0 & 0 & 0 & Q_{44}^{\mathrm{LL}} & 2Q_{41}^{\mathrm{LL}} \\ 0 & 0 & 0 & 0 & Q_{14}^{\mathrm{LL}} & Q_{66}^{\mathrm{LL}} = Q_{11}^{\mathrm{LL}} - Q_{12}^{\mathrm{LL}} \end{pmatrix}$ <br> ($\times 10^{-2}$ $m^4/C^2$) | $\begin{pmatrix} 0.5137 & -0.2569 & 0.1665 & 0.6212 & 0 & 0 \\ -0.2569 & 0.5137 & 0.1665 & -0.6212 & 0 & 0 \\ 0.1665 & 0.1665 & -0.8562 & 0 & 0 & 0 \\ 0.6212 & -0.6212 & 0 & -3.343 & 0 & 0 \\ 0 & 0 & 0 & 0 & -3.343 & 1.2424 \\ 0 & 0 & 0 & 0 & 0.6212 & 0.7706 \end{pmatrix}$ <br> [41] |
| Mass coefficient of lattice polarization | $\mu_{11}^{\mathrm{L}}, \mu_{22}^{\mathrm{L}}, \mu_{33}^{\mathrm{L}}$ ($\mathrm{J \cdot m \cdot s^2 \cdot C^{-2}}$) | $1.78 \times 10^{-18}$, $1.78 \times 10^{-18}$, $1.79 \times 10^{-18}$ [b)] |
| Mass coefficient of electronic polarization | $\mu_{11}^{\mathrm{e}}, \mu_{22}^{\mathrm{e}}, \mu_{33}^{\mathrm{e}}$ ($\mathrm{J \cdot m \cdot s^2 \cdot C^{-2}}$) | $3.185 \times 10^{-22}$, $3.185 \times 10^{-22}$, $3.290 \times 10^{-22}$ |
| Damping coefficient of lattice polarization | $\gamma_{11}^{\mathrm{L}}, \gamma_{22}^{\mathrm{L}}, \gamma_{33}^{\mathrm{L}}$ ($\Omega \cdot \mathrm{m}$) | ~ parametric study [c)] |
| Damping coefficient of electronic polarization | $\gamma_{11}^{\mathrm{e}}, \gamma_{22}^{\mathrm{e}}, \gamma_{33}^{\mathrm{e}}$ ($\Omega \cdot \mathrm{m}$) | $1 \times 10^{-8}$, $1 \times 10^{-8}$, $1 \times 10^{-8}$ [d)] |
| Gradient coefficients | $G_{44}^{\mathrm{LL}}$ ($\mathrm{J \cdot m^3 \cdot C^{-2}}$) | $4.55 \times 10^{-11}$ |
| Elastic damping coefficient | $\beta$ (s) | ~ parametric study [c)] |
| Mass density | $\rho$ ($\mathrm{kg/m^3}$) | 4640 |

[a)] Values are set to zero for the related experimental data are unavailable for fitting.

[b)] These values are determined based on the frequencies of the lowest-frequency $A_1$ and E mode TO phonons experimentally measured at room temperature in bulk LNO crystals (see Appendix C2).

[c)] The polarization and elastic damping coefficients in the present model are phenomenological and may vary from sample to sample.

[d)] These are values used in the present calculation. They depend on crystal symmetry and would vary from sample to sample.

# Appendix C: Determining the Landau coefficients and other relevant parameters.

## C1. The gradient energy coefficients of $LiNbO_3$

Unlike $BaTiO_3$, the gradient energy coefficients of $LiNbO_3$ have not yet been rigorously determined. Here, we extract the gradient energy coefficient value $G_{44}^{LL}$ of $LiNbO_3$ by fitting the width of a 180° domain wall (DW) along the $x_1$ axis obtained from first-principles calculations [59]. Let us consider an Ising-type 180° DW where the only nonzero polarization component $P_3^L$ varies along the $x_1$ axis. Under this condition, the expression of $f^{\text{Landau,L}}(T, P_i^L)$, as shown in Eq. (B12), reduces to, $f^{\text{Landau,L}}(T, P_i^L) = \alpha_{33}^{LL}(T)(P_3^L)^2 + \alpha_{3333}^{LLLL}(P_3^L)^4$, where the sixth-order term is dropped as an approximation. The total free energy for this Ising-type 180° DW can therefore be written as $F = \int f dx_1$, with $f = \alpha_{33}^{LL}(T)(P_3^L)^2 + \alpha_{3333}^{LLLL}(P_3^L)^4 + \frac{1}{2} G_{44}^{LL} (\partial_1 P_3^L)^2$. At thermodynamic equilibrium, one has $\delta F / \delta P_3^L = 0$, which can be rewritten into the relation $G_{44}^{LL} \partial_1^2 P_3^L = 2\alpha_{33}^{LL}(T) P_3^L + 4\alpha_{3333}^{LLLL}(P_3^L)^3$. The latter equation has an analytical solution of $P_3^L(x_1) = P_3^0 \tanh(2x_1/w_{DW})$, with $P_3^0 = \sqrt{-\alpha_{33}^{LL}(T)/(2\alpha_{3333}^{LLLL})}$, and $w_{DW} = \sqrt{-4G_{44}^{LL}/\alpha_{33}^{LL}(T)}$. $P_3^0$ is the lattice polarization of stress-free bulk $LiNbO_3$ single crystal under zero electric fields, and $w_{DW}$ is the DW width. Rearranging the expression of $w_{DW}$ yields the relation $G_{44}^{LL} = -1/4(w_{DW})^2 \alpha_{33}^{LL}(T)$. At 0 K, first-principles calculations predict that $w_{DW} \approx 5$ Å [59]. Using the expression of $\alpha_{33}^{LL}(T)$ provided in Table 2, $\alpha_{33}^{LL}(T = 0\ \text{K}) = -0.729 \times 10^9\ \text{N m}^2\ \text{C}^{-2}$. Together, this leads to $G_{44}^{LL} = 4.55 \times 10^{-11}\ \text{J} \cdot \text{m}^3 \cdot \text{C}^{-2}$. The determination of $G_{11}^{LL}$ and $G_{33}^{LL}$ would require a DW polarization profile that involves a continuous variation of $P_3^L$ along $x_3$, and a continuous variation of $P_1^L$ along $x_1$, respectively, which is currently not available to our knowledge. The $G_{11}^{LL}$ and $G_{33}^{LL}$ are not relevant to the $\Delta P_1^L(x_3)$ considered in this study.

## C2. The effective mass and damping coefficients of the lattice polarization dynamics

The symmetry of the effective mass and damping tensors $\boldsymbol{\mu}^L$ and $\boldsymbol{\gamma}^L$ are determined by the symmetry of the structural phase that hosts the lattice polarization $\mathbf{P}^L$. Under a symmetry operation of this structural phase, the instantaneous kinetic energy density $T^L$ and dissipated energy density $D^L$, both of which are scalar quantity, need to remain invariant. $T^L$ and $D^L$ are expressed as, $T^L = \frac{1}{2} \dot{\mathbf{P}^L}^T \boldsymbol{\mu}^L \dot{\mathbf{P}^L}$, $D^L = \frac{1}{2} \dot{\mathbf{P}^L}^T \boldsymbol{\gamma}^L \dot{\mathbf{P}^L}$ [34]. Consider a symmetry operation represented by the transform matrix $\mathbf{R}$, the transformed lattice polarization is, $\mathbf{P}^{L'} = \mathbf{R}\mathbf{P}^L$. Accordingly, the transformed kinetic energy density and dissipated energy density are,

$$T^{L'} = \frac{1}{2} \dot{\mathbf{P}^{L'}}^T \boldsymbol{\mu}^{L'} \dot{\mathbf{P}^{L'}} = \frac{1}{2} \dot{\mathbf{P}^L}^T \mathbf{R}^T \boldsymbol{\mu}^{L'} \mathbf{R} \dot{\mathbf{P}^L}, \tag{C1}$$

$$D^{L'} = \frac{1}{2} \dot{\mathbf{P}^{L'}}^T \boldsymbol{\gamma}^{L'} \dot{\mathbf{P}^{L'}} = \frac{1}{2} \dot{\mathbf{P}^L}^T \mathbf{R}^T \boldsymbol{\gamma}^{L'} \mathbf{R} \dot{\mathbf{P}^L}, \tag{C2}$$

where $\boldsymbol{\mu}^{L'}$ and $\boldsymbol{\gamma}^{L'}$ are the effective mass and damping tensors in the rotated frame, respectively. The invariance ($T^{L'} = T^L$, $D^{L'} = D^L$) therefore leads to the relations $\boldsymbol{\mu}^L = \mathbf{R}^T \boldsymbol{\mu}^{L'} \mathbf{R}$, $\boldsymbol{\gamma}^L = \mathbf{R}^T \boldsymbol{\gamma}^{L'} \mathbf{R}$. Since both the mass and damping tensors should remain invariant after the transformation based on the Neumann’s principle [60], i.e. $\boldsymbol{\mu}^L = \boldsymbol{\mu}^{L'}$, $\boldsymbol{\gamma}^L = \boldsymbol{\gamma}^{L'}$, one has, $\boldsymbol{\mu}^L = \mathbf{R}^T \boldsymbol{\mu}^L \mathbf{R}$ and $\boldsymbol{\gamma}^L = \mathbf{R}^T \boldsymbol{\gamma}^L \mathbf{R}$. Applying the operation matrix for tetragonal ferroelectric $BaTiO_3$ with a 4*mm* point group into these relations, and likewise for the trigonal ferroelectric $LiNbO_3$ with a 3*m* point group, it is found that both $\boldsymbol{\mu}^{\mathrm{L}}$ and $\boldsymbol{\gamma}^{\mathrm{L}}$ are diagonal, with $\mu_{11}^{\mathrm{L}}=\mu_{22}^{\mathrm{L}}\neq\mu_{33}^{\mathrm{L}}$ and $\gamma_{11}^{\mathrm{L}}=\gamma_{22}^{\mathrm{L}}\neq\gamma_{33}^{\mathrm{L}}$.

The values of $\mu_{ii}^{\mathrm{L}}$ and $\gamma_{ii}^{\mathrm{L}}$ are temperature- and polarization-dependent [61]. In this work, we determine $\mu_{ii}^{\mathrm{L}}$ at room temperature based on the frequencies of the lowest-frequency $A_1$ and E transverse optical ($TO_1$) phonon modes measured from the Raman spectroscopy at room temperature [62–65]. For tetragonal $BaTiO_3$ bulk single crystals, the lowest-frequency $E(TO_1)$ mode, which describes the oscillation of lattice polarization component $\Delta P_1^{\mathrm{L}}(t)$ ($\Delta P_2^{\mathrm{L}}(t)$) with a wavevector along the $x_2$ ($x_1$) axis, has a resonant frequency of $\omega_1/2\pi=\omega_2/2\pi=1.139$ THz at room temperature (set to 300 K herein) at zone center (i.e., wavenumber is zero) [62]. The lowest-frequency $A_1(TO_1)$ mode, which describes the oscillation of lattice polarization component $\Delta P_3^{\mathrm{L}}(t)$ with a wavevector along either the $x_1$ or $x_2$ axis, has a resonance frequency $\omega_3/2\pi=5.336$ THz at 300 K at zone center [62]. Using the analytical relations of $\omega_i^2=K_{ii}^{\mathrm{LL}}/\mu_{ii}^{\mathrm{L}}$ ( [35,41], also see Appendix A) as well as the Landau and elastic parameters provided in Table 1 (required for calculating $K_{ii}^{\mathrm{LL}}$), we obtain that $\mu_{11}^{\mathrm{L}}=\mu_{22}^{\mathrm{L}}=1.154\times10^{-18}$ $J·m·s^2·C^{-2}$ and $\mu_{33}^{\mathrm{L}}=0.8003\times10^{-18}$ $J·m·s^2·C^{-2}$, at 300 K. For bulk $LiNbO_3$ single crystals, the lowest-frequency $E(TO_1)$ mode has a resonance frequency $\omega_1/2\pi=\omega_2/2\pi=4.56$ THz at 300 K at zone center, while the lowest-frequency $A_1(TO_1)$ mode has a resonance frequency $\omega_3/2\pi=7.56$ THz at 300 K at zone center [64,65]. Based on these values, one has $\mu_{11}^{\mathrm{L}}=\mu_{22}^{\mathrm{L}}=1.784\times10^{-18}$ $J·m·s^2·C^{-2}$ and $\mu_{33}^{\mathrm{L}}=1.789\times10^{-18}$ $J·m·s^2·C^{-2}$. The phenomenological damping coefficients $\gamma_{ii}^{\mathrm{L}}$, which vary from sample to sample, are related to the decay rates of the optical phonon modes via $\gamma_{ii}^{\mathrm{L}}=\mu_{ii}^{\mathrm{L}}\Gamma_i$ [34]. For a standard Lorentzian spectrum, $2\Gamma_i$ represents the full-width half maximum linewidth of the corresponding optical phonon modes in THz transmission spectroscopy measurement (e.g., [66]). We are not aware of any THz transmission experiments on single-domain $BaTiO_3$ and $LiNbO_3$ bulk crystals.

## C3. The Landau coefficients in $f^{\mathrm{Landau,e}}(T,P_i^{\mathrm{e}})$ and $f^{\mathrm{Landau,coup}}(P_i^{\mathrm{L}},P_i^{\mathrm{e}})$, effective mass and damping coefficients of the electronic polarization oscillation

The Landau coefficients of $BaTiO_3$ and $LiNbO_3$ in the expressions of $f^{\mathrm{Landau,e}}(T,P_i^{\mathrm{e}})$ and $f^{\mathrm{Landau,coup}}(P_i^{\mathrm{L}},P_i^{\mathrm{e}})$ are determined based on the room-temperature refractive indices, birefringence, nonlinear dielectric susceptibility, and electro-optic coefficients reported in the literature. According to Ref. [23], the electronic polarization $P_i^{\mathrm{e}}$ is defined to be zero at equilibrium under zero electric fields, yielding the constraints of $\partial f^{\mathrm{CM}}/\partial P_i^{\mathrm{e}}=0$ and $\partial^2 f^{\mathrm{CM}}/\partial {P_i^{\mathrm{e}}}^2>0$ under zero electric fields. Under these constraints, all the Landau coefficients that would lead to a nonzero $P_i^{\mathrm{e}}$ under zero electric fields were set to zero. These zero Landau coefficients are $\alpha_{11}^{\mathrm{Le}}$, $\alpha_{1111}^{\mathrm{LLLe}}$, and $\alpha_{1122}^{\mathrm{LLLe}}$ in the case of $BaTiO_3$ (see Table 1), and include $\alpha_{11}^{\mathrm{Le}}$, $\alpha_{33}^{\mathrm{Le}}$, $\alpha_{1111}^{\mathrm{LLLe}}$, $\alpha_{3311}^{\mathrm{LLLe}}$, $\alpha_{1133}^{\mathrm{LLLe}}$, $\alpha_{3333}^{\mathrm{LLLe}}$, $\alpha_{1322}^{\mathrm{LLLe}}$, and $\alpha_{2223}^{\mathrm{LLLe}}$ for $LiNbO_3$ (see Table 2).

The lowest-order Landau coefficient in the expression of $f^{\mathrm{Landau,e}}(T,P_i^{\mathrm{e}})$, $\alpha_{ij}^{\mathrm{ee}}$, follows a linear relation of $\alpha_{ij}^{\mathrm{ee}}(T)=\alpha_{ij,0}^{\mathrm{ee}}+\alpha_{ij,1}^{\mathrm{ee}}T$, where $\alpha_{ij,0}^{\mathrm{ee}}$ and $\alpha_{ij,1}^{\mathrm{ee}}$ are constants. This treatment is introduced to account for the effect of thermal expansion on the electronic dielectric permittivity (see detailed discussion in [23]). $\mu_{ij}^{\mathrm{e}}$ and $\gamma_{ij}^{\mathrm{e}}$ are the effective mass and damping coefficients of the electronic polarization, respectively. The nonzero and independent components of $\mu_{ij}^{\mathrm{e}}$ and $\gamma_{ij}^{\mathrm{e}}$ can be derived in a similar way to $\mu_{ij}^{\mathrm{L}}$ and $\gamma_{ij}^{\mathrm{L}}$ as discussed in the previous section, with $\boldsymbol{\mu}^{\mathrm{e}}=\mathbf{R}^{\mathrm{T}}\boldsymbol{\mu}^{\mathrm{e}}\mathbf{R}$, $\boldsymbol{\gamma}^{\mathrm{e}}=\mathbf{R}^{\mathrm{T}}\boldsymbol{\gamma}^{\mathrm{e}}\mathbf{R}$. Likewise, for ferroelectric $BaTiO_3$ with a tetragonal 4*mm* point group and ferroelectric $LiNbO_3$ with a 3*m* point group, one has $\mu_{11}^{\mathrm{e}}=\mu_{22}^{\mathrm{e}}\neq\mu_{33}^{\mathrm{e}}$ and $\gamma_{11}^{\mathrm{e}}=\gamma_{22}^{\mathrm{e}}\neq\gamma_{33}^{\mathrm{e}}$, where the subscript ‘3’ indicates the polar *c* axis. In this regard, the ordinary and extraordinary complex refractive indices ($n_{\mathrm{o}}=n_{11}=n_{22}$, $n_{\mathrm{e}}=n_{33}$) can be determined separately, as discussed below.

The parameters were determined sequentially based on the experimentally measured refractive indices $n_{ij}$ and birefringence $\Delta n$ [42,67–72], then the nonlinear optical-frequency dielectric susceptibility $\chi_{ijk}^{(2)}$ [73], followed by the unclamped d.c. EO tensor $r_{ijk}^{\sigma}$ [74]. Specifically, we first use linear optical properties ($n_{ij}$ and $\Delta n$) to determine the harmonic/lower order Landau coefficients related to electronic polarization along with $\mu_{ij}^{\mathrm{e}}$ and $\gamma_{ij}^{\mathrm{e}}$. We then use the experimentally measured optical SHG susceptibility $\chi_{ijk}^{(2)}(2\omega)$ and the d.c. EO coefficients $r_{ijk}$ to determine the remaining higher-order Landau coefficients.

**Refractive Indices and Birefringence**. For both tetragonal $BaTiO_3$ and trigonal $LiNbO_3$, the dielectric susceptibility tensor $\chi_{ij}^{(1)}$ is diagonal in the crystal-physics coordinate ($x_1$-$x_2$-$x_3$) system. Consequently, the refractive indices are written as $n_i^2=1/B_{ii}=\kappa_{ii}=1+\chi_{ii}^{(1)}$, $i$=1,2,3. When shining an optical-frequency ($\omega/2\pi\sim10^{14}$ Hz) light to the ferroelectric, the optical electric field induced change in the lattice polarization $\Delta P_i^{\mathrm{L}}$ is much smaller than the induced electronic polarization $\Delta P_i^{\mathrm{e}}$ because the resonant frequencies of $P_i^{\mathrm{L}}$ for $BaTiO_3$ and $LiNbO_3$ [35] are two orders of magnitude smaller than the frequency of the optical electric field. Therefore, $P_i^{\mathrm{L}}$ is fixed to its zero-field value, i.e., $P_i^{\mathrm{L}}\approx P_i^{0}$, and does not contribute to $\chi_{ii}^{(1)}(\omega)$, i.e., $\chi_{ii}^{(1)}(\omega)\approx\chi_{ii}^{(1),\mathrm{e}}(\omega)$. The refractive indices $n_{11}$ and $n_{33}$ can thus be written as,

$$n_{ii}(\omega) \approx \left[1+\chi_{ii}^{(1),\mathrm{e}}(\omega)\right]^{\frac{1}{2}} = \left[1+\frac{1}{\kappa_0}\frac{1}{K_{ii}^{\mathrm{ee}}-\mu_{ii}^{\mathrm{e}}\omega^2-\mathbf{i}\omega\gamma_{ii}^{\mathrm{e}}}\right]^{\frac{1}{2}}, \tag{C3}$$

where $K_{ii}^{\mathrm{ee}}=\partial^2 f^{\mathrm{CM}}/\partial {P_i^{\mathrm{e}}}^2\big|_{P_i^{\mathrm{e}}=P_i^{\mathrm{e},0}}$, with $i$=1,3. As mentioned earlier, one has $P_i^{\mathrm{e},0}=0$ based on the definition of electronic polarization. In tetragonal $BaTiO_3$ and trigonal $LiNbO_3$, $P_1^{\mathrm{L},0}=P_2^{\mathrm{L},0}=0$, $P_3^{\mathrm{L},0}\neq0$. For stress-free bulk $BaTiO_3$ single crystals under zero electric fields, using the expressions of $f^{\mathrm{CM}}$ provided in Appendix B, we write down the explicit expressions of $K_{33}^{\mathrm{ee}}$ and $K_{11}^{\mathrm{ee}}$ as,

$$K_{33}^{\mathrm{ee}} = 2\alpha_{11}^{\mathrm{ee}}(T)+2\alpha_{1111}^{\mathrm{LLee}}\left(P_3^{\mathrm{L},0}\right)^2,\ \ K_{11}^{\mathrm{ee}} = 2\alpha_{11}^{\mathrm{ee}}(T)+2\alpha_{1122}^{\mathrm{LLee}}\left(P_3^{\mathrm{L},0}\right)^2, \tag{C4}$$

where the value of $P_3^{\mathrm{L},0}$ can be obtained by minimizing $f^{\mathrm{Landau,L}}(T,P_i^{\mathrm{L}})$, in which all the lattice Landau coefficients are taken from Ref. [57]. Equations (C1-2) express the refractive indices of $BaTiO_3$ in terms of the LGD coefficients ($\alpha_{11}^{\mathrm{ee}}(T)$, $\alpha_{1111}^{\mathrm{LLee}}$ and $\alpha_{1122}^{\mathrm{LLee}}$) and the electronic dynamical parameters ($\gamma_{11}^{\mathrm{e}}$, $\gamma_{33}^{\mathrm{e}}$, $\mu_{11}^{\mathrm{e}}$, $\mu_{33}^{\mathrm{e}}$). In this work, $\alpha_{11}^{\mathrm{ee}}(T)$, $\alpha_{1111}^{\mathrm{LLee}}$ and $\alpha_{1122}^{\mathrm{LLee}}$ are taken directly from [23]. $\gamma_{11}^{\mathrm{e}}$, $\gamma_{33}^{\mathrm{e}}$, $\mu_{11}^{\mathrm{e}}$, $\mu_{33}^{\mathrm{e}}$ are determined by fitting the real parts of the calculated $n_{11}(\omega)$, $n_{33}(\omega)$, and the birefringence $\Delta n(\omega)= n_{11}(\omega)-n_{33}(\omega)$ to the experimentally measured values.

For stress-free bulk $LiNbO_3$ crystal, $K_{33}^{\mathrm{ee}}$ and $K_{11}^{\mathrm{ee}}$ are given as,

$$K_{33}^{\mathrm{ee}} = 2\alpha_{33}^{\mathrm{ee}}(T)+2\alpha_{3333}^{\mathrm{LLee}}\left(P_3^{\mathrm{L},0}\right)^2,\ \ K_{11}^{\mathrm{ee}} = 2\alpha_{11}^{\mathrm{ee}}(T)+2\alpha_{3311}^{\mathrm{LLee}}\left(P_3^{\mathrm{L},0}\right)^2. \tag{C5}$$

Here, we determine the values of $\gamma_{11}^{\mathrm{e}}$, $\gamma_{33}^{\mathrm{e}}$, $\mu_{11}^{\mathrm{e}}$, $\mu_{33}^{\mathrm{e}}$, $\alpha_{11}^{\mathrm{ee}}(T)$, $\alpha_{33}^{\mathrm{ee}}(T)$, $\alpha_{3311}^{\mathrm{LLee}}$ and $\alpha_{3333}^{\mathrm{LLee}}$ of $LiNbO_3$ by fitting the real parts of complex-valued $n_{11}(\omega)$, $n_{33}(\omega)$, and $\Delta n(\omega)$, which can be calculated via Eqs. (C3,5), to the corresponding experimental data for $LiNbO_3$ [67–69].

**SHG Susceptibility**. Using the procedures similar to those in Appendix A, the SHG susceptibility $\chi_{ijk}^{(2)}(2\omega;\omega,\omega)$ at optical frequencies ($\omega/2\pi \sim 10^{14}$ Hz) can be expanded into, $\chi_{ijk}^{(2)}(2\omega;\omega,\omega) \approx -\frac{1}{2}\kappa_0^2 C_{mnl}^{\mathrm{eee}}\chi_{im}^{(1),\mathrm{e}}(2\omega)\chi_{jn}^{(1),\mathrm{e}}(\omega)\chi_{kl}^{(1),\mathrm{e}}(\omega)$, where $C_{mnl}^{\mathrm{eee}} = \partial^3 f^{\mathrm{CM}}/(\partial P_m^e \partial P_n^e \partial P_l^e)\big|_{P_m^{\mathrm{e}}=0}$, $m$, $n$, $l$ = 1,2,3. We note that the real parts of the complex-valued SHG susceptibility $\chi_{ijk}^{(2)}$ components can either be positive or negative, reflecting whether the induced second-order polarization is in phase or out of phase with the product of the applied electric fields. For tetragonal $BaTiO_3$, the real parts of $\chi_{113}^{(2)}$, $\chi_{311}^{(2)}$ and $\chi_{333}^{(2)}$ are all negative [75]. The corresponding expressions are given by,

$$\chi_{113}^{(2)}(2\omega;\omega,\omega) \approx -\kappa_0^2 C_{113}^{\mathrm{eee}}\chi_{11}^{(1),\mathrm{e}}(2\omega)\chi_{11}^{(1),\mathrm{e}}(\omega)\chi_{33}^{(1),\mathrm{e}}(\omega), \tag{C6a}$$

$$\chi_{311}^{(2)}(2\omega;\omega,\omega) \approx -\frac{1}{2}\kappa_0^2 C_{311}^{\mathrm{eee}}\chi_{33}^{(1),\mathrm{e}}(2\omega)\left[\chi_{11}^{(1),\mathrm{e}}(\omega)\right]^2, \tag{C6b}$$

$$\chi_{333}^{(2)}(2\omega;\omega,\omega) \approx -\frac{1}{2}\kappa_0^2 C_{333}^{\mathrm{eee}}\chi_{33}^{(1),\mathrm{e}}(2\omega)\left[\chi_{33}^{(1),\mathrm{e}}(\omega)\right]^2, \tag{C6c}$$

with $C_{113}^{\mathrm{eee}}=2\alpha_{1122}^{\mathrm{Leee}}P_3^{\mathrm{L},0}$, $C_{331}^{\mathrm{eee}}=C_{113}^{\mathrm{eee}}=6\alpha_{1111}^{\mathrm{Leee}}P_3^{\mathrm{L},0}$ for stress-free bulk $BaTiO_3$ single crystals. Since $\chi_{ii}^{(1),\mathrm{e}}(\omega)$ can be calculated from the refractive indices [see Eqs. (C3,4)], a knowledge of the SHG susceptibilities $\chi_{113}^{(2)}$, $\chi_{311}^{(2)}$ and $\chi_{333}^{(2)}$, whose experimental values in stress-free bulk $BaTiO_3$ single crystals at room temperature (300 K) are available in [42,76], allows for the determination of $\alpha_{1122}^{\mathrm{Leee}}$ and $\alpha_{1111}^{\mathrm{Leee}}$. For trigonal $LiNbO_3$, the real parts of $\chi_{311}^{(2)}$, $\chi_{322}^{(2)}$ and $\chi_{333}^{(2)}$ are negative, whereas the real part of $\chi_{222}^{(2)}$ is positive [77], the expressions of these components are given as,

$$\chi_{311}^{(2)}(2\omega;\omega,\omega) \approx -\frac{1}{2}\kappa_0^2 C_{311}^{\mathrm{eee}}\chi_{33}^{(1),\mathrm{e}}(2\omega)\left[\chi_{11}^{(1),\mathrm{e}}(\omega)\right]^2, \tag{C7a}$$

$$\chi_{322}^{(2)}(2\omega;\omega,\omega) \approx -\frac{1}{2}\kappa_0^2 C_{322}^{\mathrm{eee}}\chi_{33}^{(1),\mathrm{e}}(2\omega)\left[\chi_{11}^{(1),\mathrm{e}}(\omega)\right]^2, \tag{C7b}$$

$$\chi_{222}^{(2)}(2\omega;\omega,\omega) \approx -\frac{1}{2}\kappa_0^2 C_{222}^{\mathrm{eee}}\chi_{11}^{(1),\mathrm{e}}(2\omega)\left[\chi_{11}^{(1),\mathrm{e}}(\omega)\right]^2, \tag{C7c}$$

$$\chi_{333}^{(2)}(2\omega;\omega,\omega) \approx -\frac{1}{2}\kappa_0^2 C_{333}^{\mathrm{eee}}\chi_{33}^{(1),\mathrm{e}}(2\omega)\left[\chi_{33}^{(1),\mathrm{e}}(\omega)\right]^2, \tag{C7d}$$

with $C_{311}^{\mathrm{eee}}=C_{322}^{\mathrm{eee}}=2\alpha_{3311}^{\mathrm{Leee}}P_3^{\mathrm{L},0}$, $C_{222}^{\mathrm{eee}}=6\alpha_{3222}^{\mathrm{Leee}}P_3^{\mathrm{L},0}$, and $C_{333}^{\mathrm{eee}}=6\alpha_{3333}^{\mathrm{Leee}}P_3^{\mathrm{L},0}$ for stress-free bulk $LiNbO_3$ single crystals. Because $\chi_{ii}^{(1),\mathrm{e}}(\omega)$ can be determined based on the refractive indices, here we determine $\alpha_{3311}^{\mathrm{Leee}}$, $\alpha_{3222}^{\mathrm{Leee}}$ and $\alpha_{3333}^{\mathrm{Leee}}$ by comparing the calculated $\chi_{311}^{(2)}$, $\chi_{322}^{(2)}$, $\chi_{222}^{(2)}$ and $\chi_{333}^{(2)}$ to experimentally measured values of $LiNbO_3$ at room temperature (300 K) [73] .

**Unclamped d.c. EO Coefficients.** In the d.c. limit ($\Omega=0$), the unclamped d.c. EO coefficient $r_{232}^{\sigma}(\omega;0)$, $r_{113}^{\sigma}(\omega;0)$, and $r_{333}^{\sigma}(\omega;0)$ of tetragonal $BaTiO_3$ (precisely, see Eq. (9) and discussion therein) can be written as,

$$r_{232}^{\sigma}(\omega;0) = \frac{1}{2}\kappa_0^2 C_{232}^{\mathrm{eeL}}\frac{\chi_{22}^{(1),\mathrm{e}}(\omega)\chi_{33}^{(1),\mathrm{e}}(\omega)\chi_{22}^{(1),\mathrm{L}}(0)}{\left(1+\chi_{22}^{(1),\mathrm{e}}(\omega)\right)\left(1+\chi_{33}^{(1),\mathrm{e}}(\omega)\right)}, \tag{C8a}$$

$$r_{113}^{\sigma}(\omega;0) = \frac{1}{2}\kappa_0^2 C_{113}^{\text{eeL}} \frac{\chi_{11}^{(1),\text{e}}(\omega)\chi_{11}^{(1),\text{e}}(\omega)\chi_{33}^{(1),\text{L}}(0)}{\left(1+\chi_{11}^{(1),\text{e}}(\omega)\right)^2}, \tag{C8b}$$

$$r_{333}^{\sigma}(\omega;0) = \frac{1}{2}\kappa_0^2 C_{333}^{\text{eeL}} \frac{\chi_{33}^{(1),\text{e}}(\omega)\chi_{33}^{(1),\text{e}}(\omega)\chi_{33}^{(1),\text{L}}(0)}{\left(1+\chi_{33}^{(1),\text{e}}(\omega)\right)^2}, \tag{C8c}$$

with $C_{232}^{\text{eeL}}=\alpha_{1212}^{\text{LLee}}P_3^{\text{L},0}$, $C_{113}^{\text{eeL}}=4\alpha_{1122}^{\text{LLee}}P_3^{\text{L},0}$, and $C_{333}^{\text{eeL}} = 4\alpha_{1111}^{\text{LLee}}P_3^{\text{L},0}$ for stress-free bulk $BaTiO_3$ single crystals. Here, the sign of the real part of $r_{ijk}^{\sigma}(\omega;0)$ is determined by assuming $P_3^{\text{L},0}>0$ (i.e., along the $[001]_c$ direction; c: cubic). Under this assumption, one has $r_{232}^{\sigma}>0$, $r_{113}^{\sigma}>0$, and $r_{333}^{\sigma}>0$ for tetragonal $BaTiO_3$ [78]. As a result, $\alpha_{1212}^{\text{LLee}}>0$, $\alpha_{1122}^{\text{LLee}}>0$, and $\alpha_{1111}^{\text{LLee}}>0$. All the electronic polarization related Landau coefficients for $BaTiO_3$ have either been determined previously in [23] ($\alpha_{11}^{\text{ee}}(T)$, $\alpha_{1111}^{\text{LLee}}$, $\alpha_{1122}^{\text{LLee}}$, and $\alpha_{1212}^{\text{LLee}}$) or in this study via the SHG susceptibility ($\alpha_{1122}^{\text{Leee}}$ and $\alpha_{1111}^{\text{Leee}}$). Based on these Landau coefficients and other parameters determined from the previous steps, we calculate these d.c. EO coefficients via Eqs. (C8a-c). The predicted unclamped EO coefficients are on the same order of magnitude with the experimental measurement. For example, at the light wavelength of 633 nm ($\omega/2\pi$= 473.6 THz) and 300 K, the predicted $r_{232}^{\sigma}(\omega;0)$, $r_{333}^{\sigma}(\omega;0)$ of bulk BTO single crystal are 1399.2 pm/V, 108.5 pm/V, which are comparable to the experimentally measured values of 1300 pm/V, 105.0 pm/V, respectively [42]. In addition, in tetragonal BTO, the symmetry requires, $r_{131}^{\sigma}(\omega;0)= r_{232}^{\sigma}(\omega;0)$. At the light wavelength of 633 nm, $r_{131}^{\sigma}(\omega;0) \approx 1400$ pm/V as mentioned in the main text, matching $r_{232}^{\sigma}(\omega;0)$.

For $LiNbO_3$, with the convention $P_3^{\text{L},0}>0$, the EO coefficients satisfy $r_{222}^{\sigma}>0$, $r_{113}^{\sigma}>0$, $r_{333}^{\sigma}>0$, and $r_{131}^{\sigma}>0$ [79]. The expressions of $r_{222}^{\sigma}(\omega;0)$, $r_{113}^{\sigma}(\omega;0)$, $r_{333}^{\sigma}(\omega;0)$, and $r_{131}^{\sigma}(\omega;0)$ are given by,

$$r_{222}^{\sigma}(\omega;0) \approx \frac{1}{2}\kappa_0^2 C_{222}^{\text{eeL}} \frac{\chi_{22}^{(1),\text{e}}(\omega)\chi_{22}^{(1),\text{e}}(\omega)\chi_{22}^{(1),\text{L}}(0)}{\left(1+\chi_{22}^{(1),\text{e}}(\omega)\right)^2}, \tag{C9a}$$

$$r_{113}^{\sigma}(\omega;0) \approx \frac{1}{2}\kappa_0^2 C_{113}^{\text{eeL}} \frac{\chi_{11}^{(1),\text{e}}(\omega)\chi_{11}^{(1),\text{e}}(\omega)\chi_{33}^{(1),\text{L}}(0)}{\left(1+\chi_{11}^{(1),\text{e}}(\omega)\right)^2}, \tag{C9b}$$

$$r_{333}^{\sigma}(\omega;0) \approx \frac{1}{2}\kappa_0^2 C_{333}^{\text{eeL}} \frac{\chi_{33}^{(1),\text{e}}(\omega)\chi_{33}^{(1),\text{e}}(\omega)\chi_{33}^{(1),\text{L}}(0)}{\left(1+\chi_{33}^{(1),\text{e}}(\omega)\right)^2}, \tag{C9c}$$

$$r_{131}^{\sigma}(\omega;0) \approx \frac{1}{2}\kappa_0^2 C_{131}^{\text{eeL}} \frac{\chi_{11}^{(1),\text{e}}(\omega)\chi_{33}^{(1),\text{e}}(\omega)\chi_{11}^{(1),\text{L}}(0)}{\left(1+\chi_{11}^{(1),\text{e}}(\omega)\right)\left(1+\chi_{33}^{(1),\text{e}}(\omega)\right)}, \tag{C9d}$$

with $C_{222}^{\text{eeL}}=-2\alpha_{2311}^{\text{LLee}}P_3^{\text{L},0}$, $C_{113}^{\text{eeL}}=4\alpha_{3311}^{\text{LLee}}P_3^{\text{L},0}$, $C_{333}^{\text{eeL}}=4\alpha_{3333}^{\text{LLee}}P_3^{\text{L},0}$, and $C_{131}^{\text{eeL}} = \alpha_{1313}^{\text{LLee}}P_3^{\text{L},0}$. $\alpha_{3311}^{\text{LLee}}$ and $\alpha_{3333}^{\text{LLee}}$ have already been determined based on the refractive indices. Here we determine $\alpha_{2311}^{\text{LLee}}$ and $\alpha_{1313}^{\text{LLee}}$, which are not related to the SHG susceptibility by symmetry, by fitting the $r_{222}^{\sigma}(\omega;0)$ and $r_{131}^{\sigma}(\omega;0)$ calculated via Eqs. (C9a,d) to experimental measurement [74]. In particular, because the main results are focused on the dynamic EO response of $LiNbO_3$ at 1550 nm ($\omega/2\pi \sim 193.41$ THz) at 300 K, we determine the $\alpha_{2311}^{\text{LLee}}$ and $\alpha_{1313}^{\text{LLee}}$ based on the room-temperature experimental measurements of $r_{222}^{\sigma}(\omega;0)$ and $r_{131}^{\sigma}(\omega;0)$ in the 1200-1600 nm range ($\omega/2\pi \sim 187$ to 250 THz).

Figure 5 summarizes the experimentally measured refractive indices, optical SHG susceptibilities, and unclamped d.c. EO coefficients of the $BaTiO_3$ and/or $LiNbO_3$ bulk single crystals as well as these properties calculated using the relevant coefficients listed in Table 1 and 2.

## Appendix D. Dynamical phase-field simulations of dynamic dielectric susceptibility $\chi_{ij}^{(1),\mathrm{L}}(z, \Omega)$ and piezoelectric tensors $d_{kmn}(z, \Omega)$ in a ferroelectric membrane

We consider a weak modulation electric field, in which case the dynamic oscillation of the total polarization still centers on the polarization value at zero electric field (denoted as $P_i^0$). Based on [23], the electronic polarization is zero under zero electric fields, thus $P_i^0$ is contributed by the lattice polarization, $P_i^0 = P_i^{\mathrm{L},0}$. In this regard, these weak-field dynamic dielectric susceptibility tensor $\chi_{ij}^{(1),\mathrm{L}}$ and piezoelectric tensors $d_{kmn}$ can be evaluated by only solving the coupled equations of motion for lattice polarization $P_i^{\mathrm{L}}$ and mechanical displacement $u_i$ in the framework of the dynamical phase-field model (DPFM) [24,33–35,41,43,55,80] under $P_i^{\mathrm{e}}=0$.

A spatially uniform Gaussian-windowed sinusoidal electric-field pulse, $E_k(t)=E_k^0 \mathrm{e}^{-\frac{(t-5\tau)^2}{2\tau^2}}\cos[\omega_0(t-5\tau)]$, is applied to the ferroelectric membrane. Here, we set $E_k^0=0.1$ MV/m, $\tau=0.05$ ps, with $\omega_0/2\pi=4$ THz. Under this set-up, both $P_i^{\mathrm{L}}$ and $u_i$ oscillate within the linear regime, and the electric-field pulse has a broad frequency window, allowing us to evaluate broadband frequency dependence of $\chi_{ij}^{(1),L}(z, \Omega)$ and $d_{kmn}(z, \Omega)$ in one group of DPFM simulation. The thickness-averaged lattice susceptibility is evaluated via $\chi_{kk}^{(1),\mathrm{L}}(\Omega) = \frac{1}{\kappa_0}\frac{\partial\langle\Delta P_k^L\rangle(\Omega)}{\partial E_k(\Omega)}$, where $\langle\Delta P_k^L\rangle(\Omega)$ is obtained by averaging the temporal response $\Delta P_k^{\mathrm{L}}(z,t)$ over the thickness direction and then transformed into the frequency domain for further extraction of the modulus and imaginary part shown in Figs. 2 and 3. The thickness-averaged dynamic piezoelectric tensor is calculated as $d_{kij}(\Omega)=\frac{\partial\langle\Delta\varepsilon_{ij}\rangle(\Omega)}{\partial E_k(\Omega)}$. The membrane is described using a cell size of $\Delta z=1$ nm. Air layers are included above and below the membrane, each with a thickness of 10 cells (10 nm). The coupled equations of motion for $P_i^{\mathrm{L}}$ and $u_i$ are numerically solved using a time step of $\Delta t=10^{-15}$ s. Instead of coupling the dynamics of $P_i^{\mathrm{L}}$ and $u_i$ with the dynamics of electromagnetic fields (described by Maxwell’s equation, demonstrated in [43,55]), we omit the generation of radiation electric field by the time-varying polarization current $\partial P_i^{\mathrm{L}}/\partial t$ in this work. Instead, electrostatic equilibrium equation, $\nabla \cdot \left(\kappa_0\kappa_{\mathrm{b}}E_i^{\mathrm{d}} + P_i^{\mathrm{L}}\right) = 0$, is solved for each time step, where $\kappa_{\mathrm{b}}$ is a scalar background permittivity [23,81,82]. This approximation is acceptable mainly because the bidirectional polarization-photon coupling is not significant in the tens of GHz and lower frequencies [55].

Neumann boundary condition of $\partial P_i^{\mathrm{L}}/\partial z=0$, along with the stress and mechanical displacement continuity conditions are applied to the two membrane/air interfaces. By setting the elastic stiffness coefficients of the air phase close to zero, the stress-free surfaces are automatically incorporated in the simulations. $\kappa_{\mathrm{b}}$ is set to 5 in the ferroelectric BTO or LNO layer. A high $\kappa_{\mathrm{b}}$ of $10^5$ is utilized in the air layers above and below the membrane, which would strongly suppress the depolarization field arising from the surface polarization charge. In practice, such screening may result from the electronic and ionic defects accumulated at the surfaces or the addition of a metallic electrode.

The quality factor of the $n=1$ cavity BAW-enhanced mode is given by $Q=\sqrt{\left(\Omega_{\mathrm{n}=1}^{\mathrm{ph,eff}}\right)^2+\left(\Gamma_{\mathrm{n}=1}^{\mathrm{ph}}\right)^2}\Big/2\Gamma_{\mathrm{n}=1}^{\mathrm{ph}}$, where $\Omega_{\mathrm{n}=1}^{\mathrm{ph,eff}}$ and $\Gamma_{\mathrm{n}=1}^{\mathrm{ph}}$ can be extracted by fitting the DPFM-simulated $\chi_{11}^{(1),\mathrm{L}}(\Omega)$ using the analytical expression in Eq. (20). Under extremely low damping coefficients, we extract $Q$ by fitting the DPFM-simulated time-domain polarization oscillation via $\mathbf{P}(t) = \mathbf{P}^0 + \sum_{n=1,2,3\ldots} A_n e^{-\Gamma_{\mathrm{n}}t}\cos(\Omega_{\mathrm{n}}t+\phi_{\mathrm{n}})$, with $Q=\sqrt{(\Omega_{\mathrm{n}=1})^2+(\Gamma_{\mathrm{n}=1})^2}/2\Gamma_{\mathrm{n}=1}$, where $\Omega_{\mathrm{n}=1}$ is the frequency of the lowest acoustic phonon mode and $\Gamma_{\mathrm{n}=1}$ is the corresponding decay rate.

# Appendix E. Detailed procedures of deriving $\boldsymbol{\chi_{11}^{(1),\mathrm{reg}}}$, $\boldsymbol{\Omega_{\mathrm{n}}^{\mathrm{ph,eff}}}$, $\boldsymbol{\Omega^{\mathrm{f}}}$, $\boldsymbol{\Gamma_{\mathrm{n}}^{\mathrm{ph}}}$, and $\boldsymbol{\Gamma^{\mathrm{f}}}$

According to Eqs.(13,14), the susceptibility can be rewritten as,

$$\chi_{11}^{(1),\mathrm{L},\sigma}(\Omega) = \frac{1}{\kappa_0 \mu_{11}^{\mathrm{L}}} \frac{1}{F(\Omega)}, \tag{E1a}$$

$$F(\Omega) = \left(\omega_{\mathrm{f}}^2 - \Omega^2\right) - \mathbf{i}\frac{\gamma_{11}^{\mathrm{L}}}{\mu_{11}^{\mathrm{L}}}\Omega - \frac{8(h_{15}^0)^2}{\mu_{11}^{\mathrm{L}}\rho d^2} \sum_{n}^{1,3,5\ldots} \left({\omega_{\mathrm{n}}^{\mathrm{ph}}}^2 - \Omega^2 - \mathbf{i}\beta\Omega^3\right)^{-1}, \tag{E1b}$$

Solving $F(z)$=0 allow for deriving the expressions of the complex poles associated with the cavity BAW and optical phonon modes, denoted as $z_{\mathrm{n}}^{\mathrm{ph}} = \Omega_{\mathrm{n}}^{\mathrm{ph,eff}} - \mathbf{i}\Gamma_{\mathrm{n}}^{\mathrm{ph}}$, $-\left(z_{\mathrm{n}}^{\mathrm{ph}}\right)^* = -\Omega_{\mathrm{n}}^{\mathrm{ph,eff}} - \mathbf{i}\Gamma_{\mathrm{n}}^{\mathrm{ph}}$, and $z^{\mathrm{f}} = \Omega^{\mathrm{f}} - \mathbf{i}\Gamma^{\mathrm{f}}$, $-\left(z^{\mathrm{f}}\right)^* = -\Omega^{\mathrm{f}} - \mathbf{i}\Gamma^{\mathrm{f}}$, respectively.

Assuming weak damping and that the individual phonon resonances are well separated in the frequency spectrum, solving $F\left(z_{\mathrm{n}}^{\mathrm{ph}}\right)$=0 near $\omega_{\mathrm{n}}^{\mathrm{ph}}$ yields,

$$\Omega_{\mathrm{n}}^{\mathrm{ph,eff}} \approx \omega_{\mathrm{n}}^{\mathrm{ph}} - \frac{4(h_{15}^0)^2}{\mu_{11}^{\mathrm{L}}\rho d^2 \omega_{\mathrm{n}}^{\mathrm{ph}} \omega_{\mathrm{f}}^2} \approx \omega_{\mathrm{n}}^{\mathrm{ph,eff}}, \tag{E2a}$$

$$\Gamma_{\mathrm{n}}^{\mathrm{ph}} \approx \frac{\beta}{2}\left(\omega_{\mathrm{n}}^{\mathrm{ph}}\right)^2 - \frac{4(h_{15}^0)^2}{\mu_{11}^{\mathrm{L}}\rho d^2 \omega_{\mathrm{n}}^{\mathrm{ph}} \omega_{\mathrm{f}}^2}\left(\frac{\gamma_{11}^{\mathrm{L}}}{\mu_{11}^{\mathrm{L}}} - \beta\omega_{\mathrm{f}}^2\right), \tag{E2b}$$

Likewise, solving $F\left(z^{\mathrm{f}}\right)$=0 near $\omega_{\mathrm{f}}$ gives rise to,

$$\Omega^{\mathrm{f}} \approx \omega_{\mathrm{f}} + \frac{4(h_{15}^0)^2}{\mu_{11}^{\mathrm{L}}\rho d^2 \omega_{\mathrm{f}}} \sum_{n}^{1,3,5\ldots} \left(\omega_{\mathrm{f}}^2 - {\omega_{\mathrm{n}}^{\mathrm{ph}}}^2\right)^{-1} \approx \omega_{\mathrm{f}}, \tag{E3a}$$

$$\Gamma^{\mathrm{f}} \approx \frac{\gamma_{11}^{\mathrm{L}}}{\mathbf{2}\mu_{11}^{\mathrm{L}}} - \frac{4(h_{15}^0)^2}{\mu_{11}^{\mathrm{L}}\rho d^2}\left(\frac{\gamma_{11}^{\mathrm{L}}}{\mu_{11}^{\mathrm{L}}} - \beta\omega_{\mathrm{f}}^2\right) \sum_{n}^{1,3,5\ldots} \left(\omega_{\mathrm{f}}^2 - {\omega_{\mathrm{n}}^{\mathrm{ph}}}^2\right)^{-2} \approx \frac{\gamma_{11}^{\mathrm{L}}}{\mathbf{2}\mu_{11}^{\mathrm{L}}}, \tag{E3b}$$

The regular part of the lattice susceptibility $\chi_{11}^{(1),\mathrm{reg}}(\Omega)$ is obtained by subtracting the retained pole terms from Eq. (E1a),

$$\begin{aligned}
&\chi_{11}^{(1),\mathrm{reg}}(\Omega) \\
&= \frac{1}{\kappa_0 \mu_{11}^{\mathrm{L}}} \left[ \frac{1}{F(\Omega)} - \frac{1}{F'(z_{\mathrm{f}})(\Omega - z^{\mathrm{f}})} + \frac{1}{\left[F'(z_{\mathrm{f}})\right]^* (\Omega + (z^{\mathrm{f}})^*)} - \sum_{n}^{1,3,5\ldots} \frac{1}{F'\left(z_{\mathrm{n}}^{\mathrm{ph}}\right)\left(\Omega - z_{\mathrm{n}}^{\mathrm{ph}}\right)} \right. \\
&\left. + \sum_{n}^{1,3,5\ldots} \frac{1}{\left[F'(z_{\mathrm{n}})\right]^* \left(\Omega + \left(z_{\mathrm{n}}^{\mathrm{ph}}\right)^*\right)} \right].
\end{aligned} \tag{E4}$$

## Appendix F. The symmetry validation of Landau free energy and gradient energy density.

Both the Landau free energy $f^{\text{Landau}}(T, P_i^{\text{L}}, P_i^{\text{e}})$ and the gradient energy density $f^{\text{grad}}(\partial_j P_i^{\text{L}})$ of a ferroelectric crystal must remain invariant under all the allowed symmetry operations of its centrosymmetric parent paraelectric phase, with $f^{\text{Landau}}(T, P_i^{\text{L}}, P_i^{\text{e}}) = f^{\text{Landau}}(T, P_i^{\text{L}\prime}, P_i^{\text{e}\prime})$ and $f^{\text{grad}}(\partial_j P_i^{\text{L}}) \equiv f^{\text{grad}}(\partial_{j'} P_i^{\text{L}'})$.

For a given symmetry operation represented by a transformation matrix **R**, the lattice and electronic polarization components transform as,

$$\mathbf{P}^{\text{L}'} = \mathbf{R} \cdot \mathbf{P}^{\text{L}}, \mathbf{P}^{\text{e}\prime} = \mathbf{R} \cdot \mathbf{P}^{\text{e}}, \tag{F1}$$

Ref. [83] lists all allowed transformation matrices **R** in the crystal physics coordinate system for $BaTiO_3$ and $LiNbO_3$, whose parent paraelectric phases belong to the cubic $m\bar{3}m$ and trigonal $\bar{3}m$ point group, respectively. An example of transforming the hexagonal crystallographic basis to the crystal-physics coordinate system for $LiNbO_3$ can be found in Ref. [41].

Based on the expressions of $f^{\text{Landau}}(T, P_i^{\text{L}}, P_i^{\text{e}})$ in Appendix B, we can evaluate the symmetry of the linear dielectric susceptibility tensor $\chi_{ij}^{(1)}$, the SHG susceptibility tensor $\chi_{ijk}^{(2)}$, and the unclamped d.c. EO tensor $r_{ijk}(\omega; 0)$. Details of evaluating these tensors have been provided in Appendix A and C. Using stress-free ferroelectric $LiNbO_3$ bulk crystal as an example,

As one example, we evaluate $\chi_{111}^{(2),P^{\text{L}}}$, which is the lattice contribution to $\chi_{111}^{(2)}(2\omega)$, noting that $\chi_{111}^{(2)}(2\omega) = \chi_{111}^{(2),P^{\text{L}}}(2\omega) + \chi_{111}^{(2),P^{\text{e}}}(2\omega)$. Using procedures similarly to those reported in Appendix A, $\chi_{111}^{(2),P^{\text{L}}}$ can be expanded into,

$$\begin{aligned} \chi_{111}^{(2),P^{\text{L}}}(2\omega) = &-\frac{1}{2}\kappa_0^2 C_{111}^{\text{LLL}} \chi_{11}^{(1),\text{L}}(2\omega)\chi_{11}^{(1),\text{L}}(\omega)\chi_{11}^{(1),\text{L}}(\omega) \\ &-\frac{1}{2}\kappa_0^2 C_{111}^{\text{Lee}} \chi_{11}^{(1),\text{L}}(2\omega)\chi_{11}^{(1),\text{e}}(\omega)\chi_{11}^{(1),\text{e}}(\omega), \end{aligned} \tag{F2}$$

Based on the expressions of $f^{\text{Landau}}(T, P_i^{\text{L}}, P_i^{\text{e}})$ of $LiNbO_3$ in Eqs. (B12-14), both third-order derivatives vanish, i.e. $C_{111}^{\text{LLL}} = C_{111}^{\text{Lee}} = 0$, with $C_{mnl}^{\text{ABC}} = \partial^3 f^{\text{Landau}} / (\partial P_m^{\text{A}} \partial P_n^{\text{B}} \partial P_l^{\text{C}})$, $A, B, C$=L,e, $m$, $n$, $l$ = 1,2,3. This gives rise to a zero $\chi_{111}^{(2),P^{\text{L}}}$, which is consistent with the 3m point group symmetry of ferroelectric $LiNbO_3$ [60].

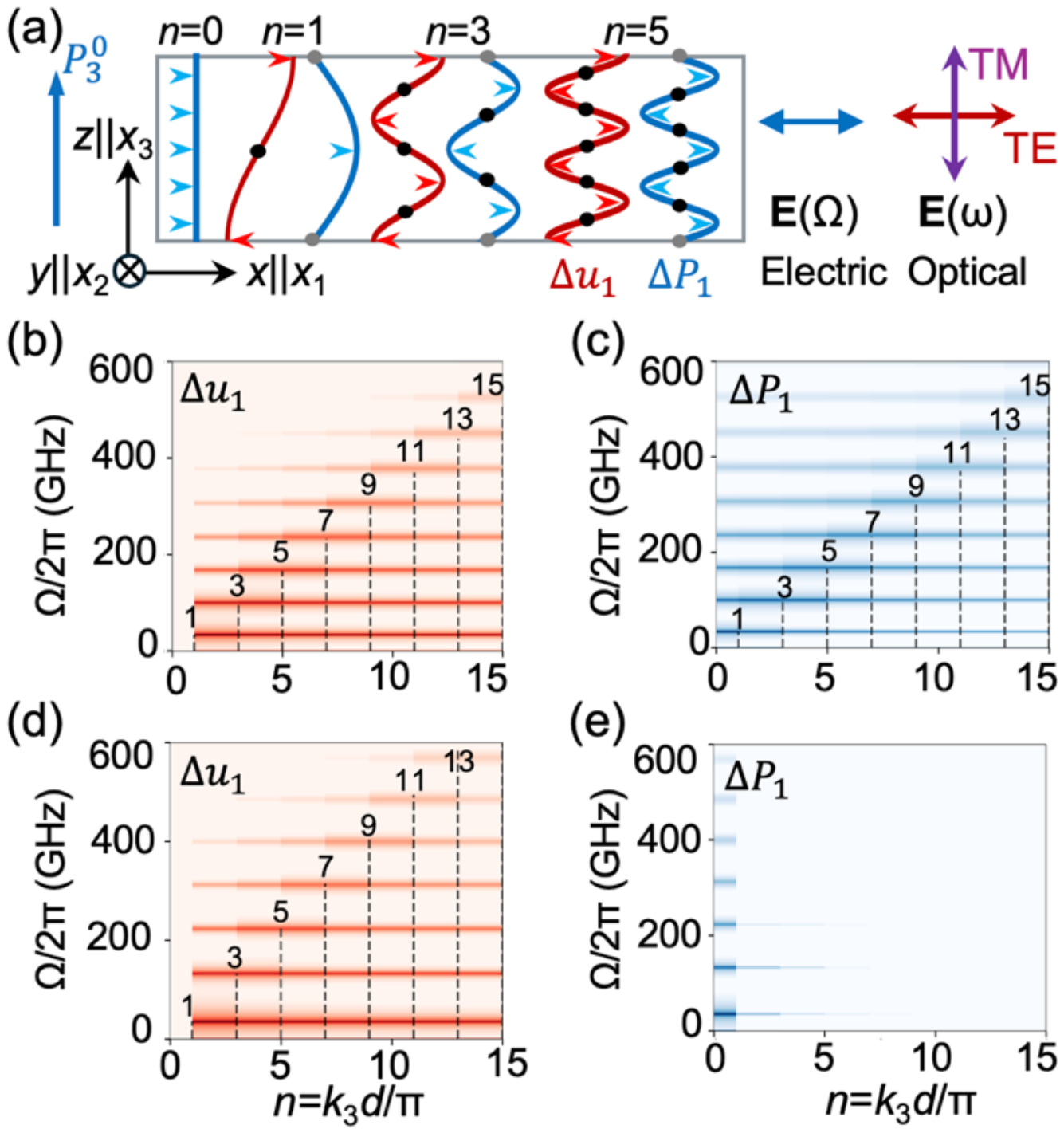

**Figure 1. (a)** Schematic of the odd-ordered ($n$=1,3,5) cavity bulk acoustic waves (BAW), $\Delta u_1(x_3,t)$, induced by the modulation electric field $E_1(\Omega)$ via converse piezoelectric effect. The cavity BAW further induces coherent cavity polarization waves, $\Delta P_1^{\mathrm{L}}(x_3,t)$, of the same wavenumbers $k_3=n\pi/d$ via direct piezoelectric effect ($d$ is the thickness of the membrane). These high-order waves coexist with the spatially uniform polarization oscillation ($k_3=0$) that is mainly induced directly by $E_1(\Omega)$. The spontaneous polarization of the $BaTiO_3$ membrane $P_3^0$ is along the polar $x_3$ axis. The $r_{51}^{\sigma}$ component of the EO tensor enables using an electric field to convert the optical electric field $\mathbf{E}(\omega)$ from a TM mode ($\mathbf{E}(\omega)||x_3$) to a TE mode ($\mathbf{E}(\omega)||x_1$), and vice versa, assuming the optical field propagates along $x_2$. 2D frequency-wavenumber spectra of **(b)** $\Delta\tilde{u}_1(k_3, \Omega)$ and **(c)** polarization component $\Delta\tilde{P}_1^{\mathrm{L}}(k_3, \Omega)$, simulated using dynamical phase-field modeling with a realistic gradient coefficient $G_{44}^{\mathrm{LL}}=2\times10^{-11}\ \mathrm{J\cdot m^3\cdot C^{-2}}$, under the excitation of a single-cycle broadband electric-field pulse (see details in Appendix D). The wavenumbers $k_3$ are represented using the harmonic number $n=k_3d/\pi$. The Black vertical lines in (b,c) indicate the odd harmonic modes. **(d,e)** Corresponding spectra simulated using a large $G_{44}^{\mathrm{LL}}=1\times10^{-6}\ \mathrm{J\cdot m^3\cdot C^{-2}}$. The polarization damping coefficient $\gamma_{11}^{\mathrm{LL}}=2\times10^{-7}\ \Omega\cdot\mathrm{m}$ and the elastic damping coefficient $\beta=1\times10^{-14}$ s are used in these simulations.

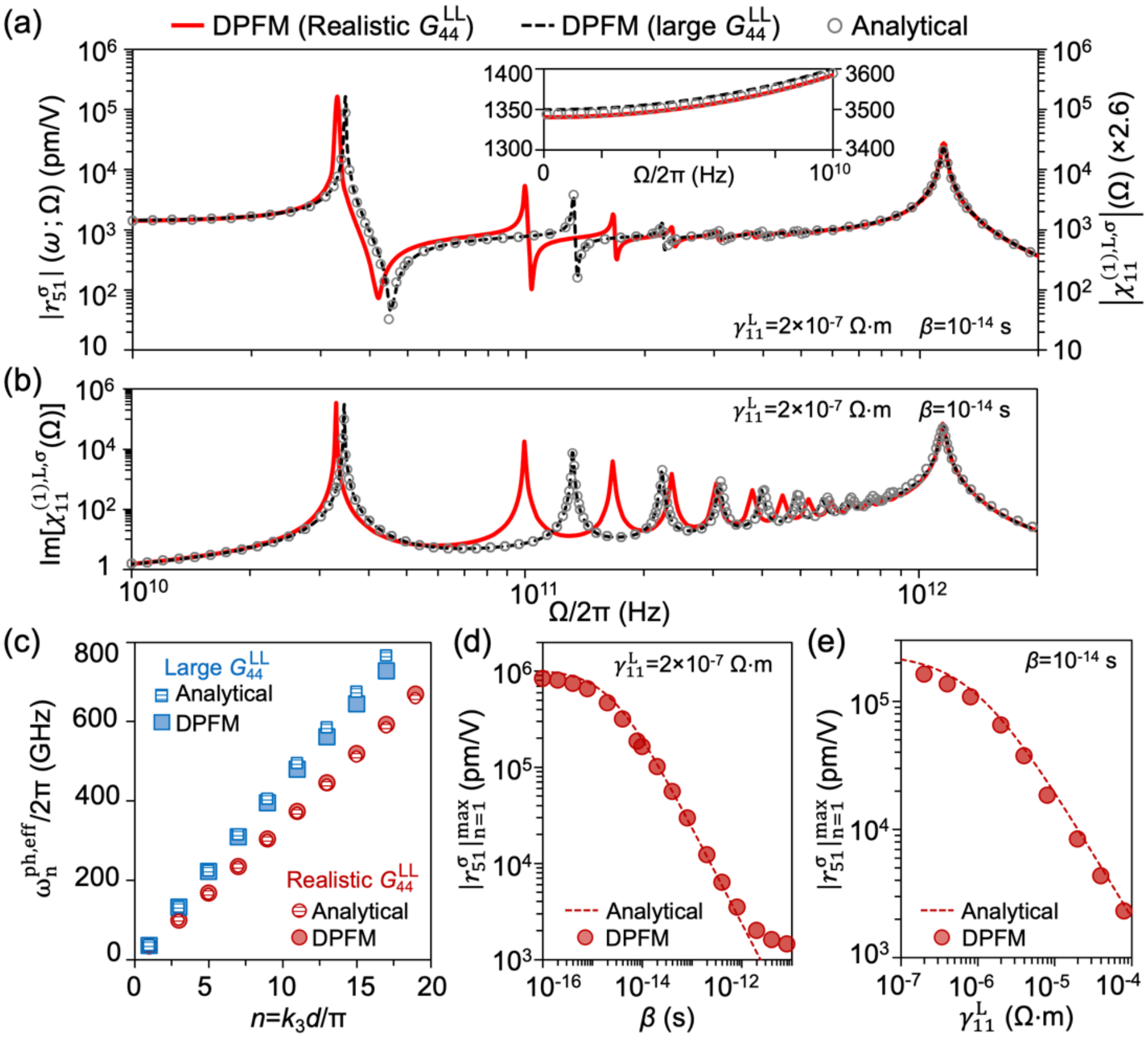

**Figure 2**. **(a)** The moduli of the unclamped EO coefficient $r_{51}^{\sigma}(\omega;\Omega)$ and lattice polarization susceptibility $\chi_{11}^{(1),\mathrm{L},\sigma}(\Omega)$ and (**b**) the imaginary part of $\chi_{11}^{(1),\mathrm{L},\sigma}(\Omega)$ as a function of the frequency $\Omega$ of the modulation electric field $E_1(\Omega)$ in a 50-nm-thick $BaTiO_3$ membrane. The frequency of the optical electric field $\omega/2\pi=193.4$ THz (1550 nm). The polarization damping coefficient $\gamma_{11}^{\mathrm{LL}}=2\times10^{-7}$ $\Omega\cdot$m and the elastic damping coefficient $\beta=1\times10^{-14}$ s. Solid red and dashed black curves show simulation results from dynamical phase-field modeling (DPFM) using realistic and large gradient coefficient $G_{44}^{\mathrm{LL}}=2\times10^{-11}$ and $1\times10^{-6}$ $\mathrm{J\cdot m^3\cdot C^{-2}}$, respectively. The open symbols denote analytical calculations. The inset shows the result for $\Omega/2\pi$ varying from 0 to $10^{10}$ Hz, in linear scale for the horizontal axis. **(c)** Resonant frequencies $\omega_n^{\mathrm{ph,eff}}$ of the cavity BAW phonons of different mode order $n=k_3\mathrm{d}/\pi$, obtained by analytical calculation and DPFM simulation under realistic and large $G_{44}^{\mathrm{LL}}$. Dependence of the peak magnitude of $|r_{51}^{\sigma}|$ at the $n=1$ cavity BAW phonon resonance on the damping coefficients **(d)** $\beta$ and **(e)** $\gamma_{11}^{\mathrm{LL}}$. Dashed lines are based on Eq. (17).

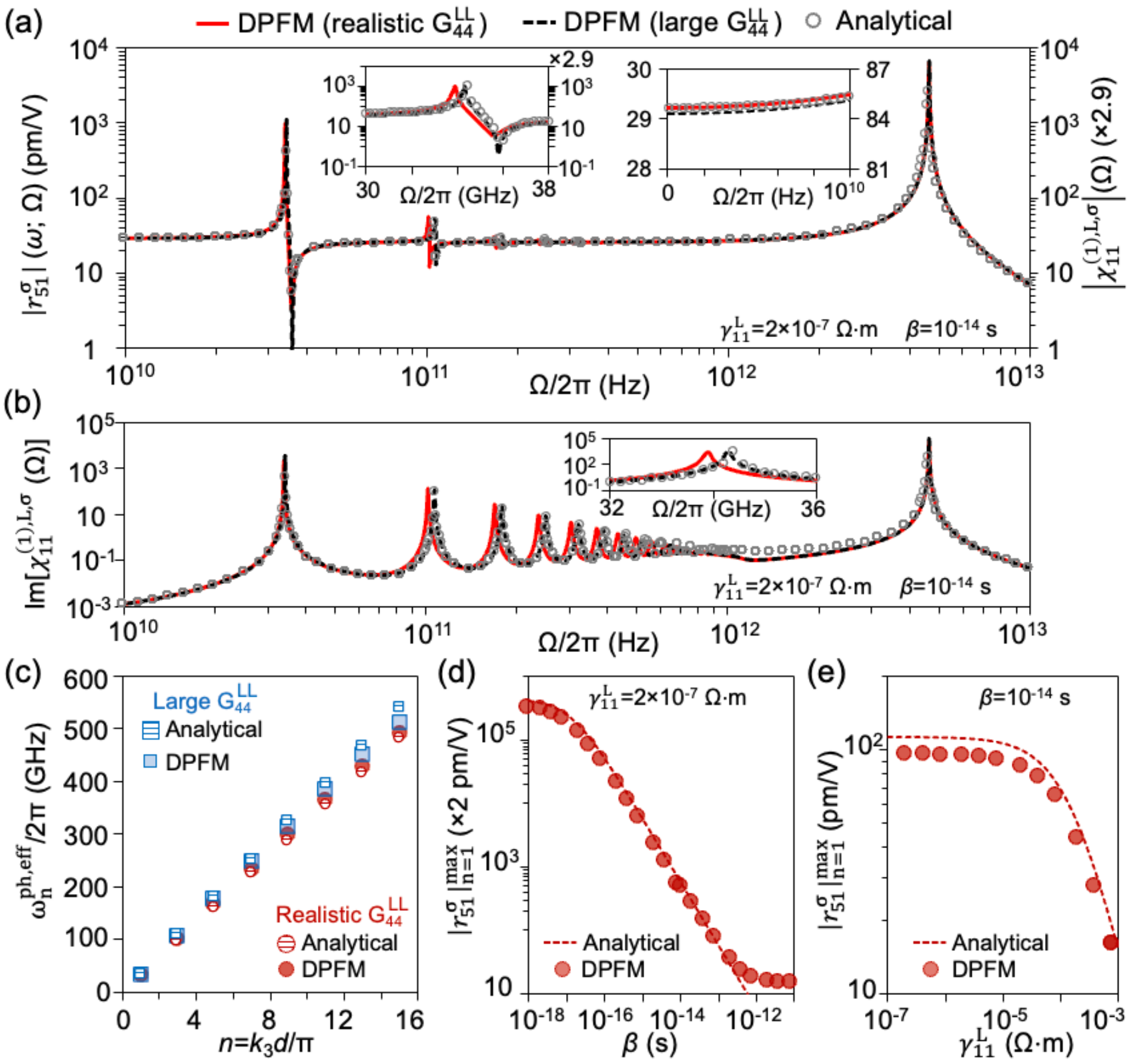

**Figure 3**. **(a)** The moduli of the unclamped EO coefficient $r_{51}^{\sigma}(\omega;\Omega)$ and lattice polarization susceptibility $\chi_{11}^{(1),\mathrm{L},\sigma}(\Omega)$ and (**b**) the imaginary part of $\chi_{11}^{(1),\mathrm{L},\sigma}(\Omega)$ as a function of the frequency $\Omega$ of the modulation electric field $\mathbf{E}(\Omega)$ in a 50-nm-thick $LiNbO_3$ membrane. The frequency of the optical electric field $\omega/2\pi=193.4$ THz (1550 nm). The polarization damping coefficient $\gamma_{11}^{\mathrm{LL}}=2\times10^{-7}$ $\Omega\cdot$m and the elastic damping coefficient $\beta=1\times10^{-14}$ s. Solid red and dashed black curves show simulation results obtained from dynamical phase-field modeling (DPFM) using realistic and large gradient coefficient $G_{44}^{\mathrm{LL}}=4.55\times10^{-11}$ and $1\times10^{-6}$ $\mathrm{J}\cdot\mathrm{m}^3\cdot\mathrm{C}^{-2}$, respectively. The open symbols denote analytical calculations. The insets show the result for $\Omega/2\pi$ varying from 0 to $10^{10}$ Hz and from 30 GHz to 38 GHz, in linear scale for the horizontal axis, respectively. **(c)** Resonant frequencies $\omega_n^{\mathrm{ph,eff}}$ of the cavity BAW phonons of different mode order $n=k_3d/\pi$, obtained by analytical calculation and DPFM simulation under realistic and large $G_{44}^{\mathrm{LL}}$. Dependence of the peak magnitude of $|r_{51}^{\sigma}|$ at the $n=1$ cavity BAW phonon resonance on the damping coefficients **(d)** $\beta$ and **(e)** $\gamma_{11}^{\mathrm{L}}$. Dashed lines are based on Eq. (17).

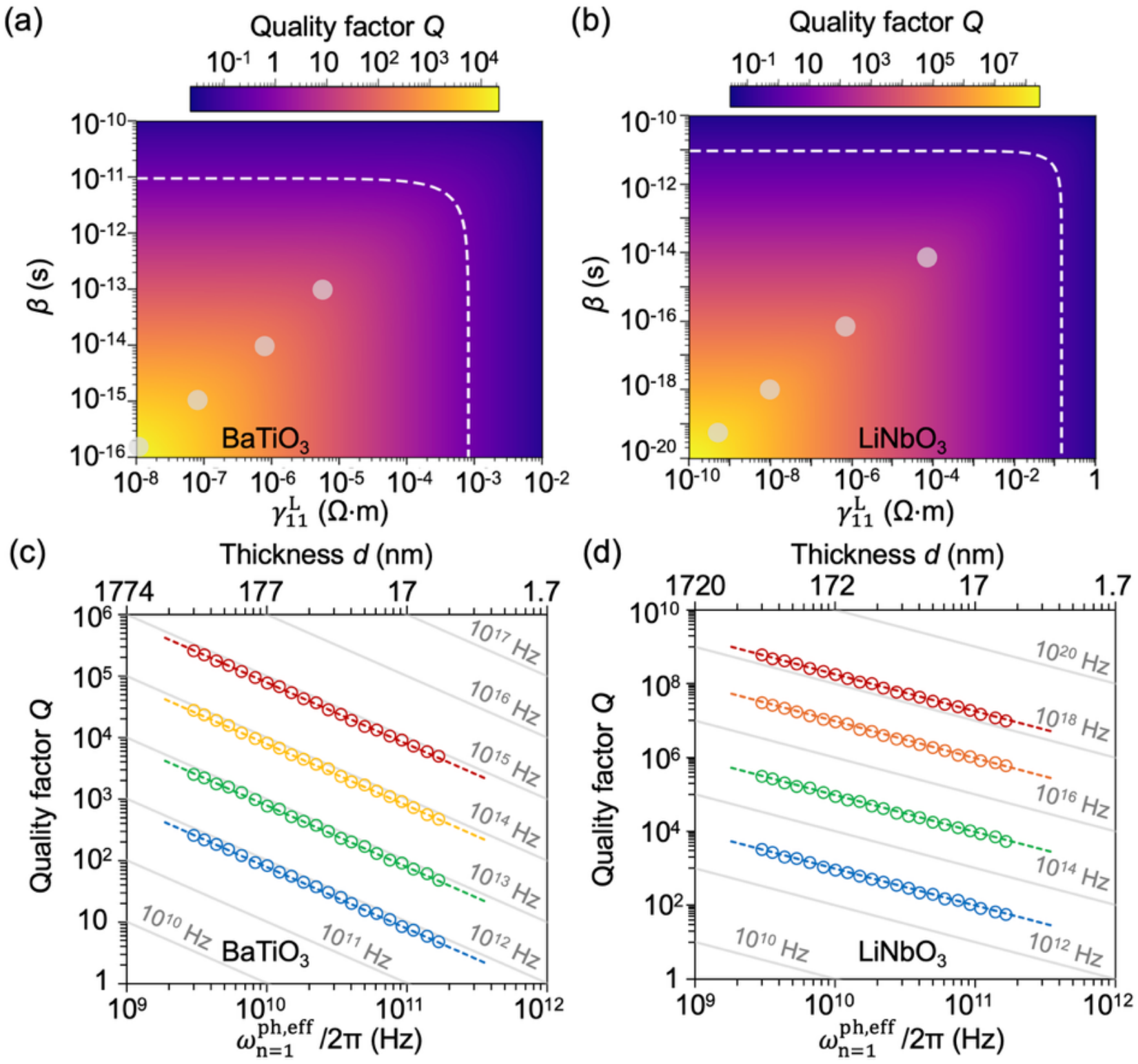

**Figure 4**. Quality factor $Q$ of the $n=1$ cavity BAW phonon resonance as a function of $\gamma_{11}^{L}$ and $\beta$ in in 50-nm-thick (**a**) $BaTiO_3$ and (**b**) $LiNbO_3$ membranes, calculated analytically based on Eq. (21). The dashed line coresponds to $Q=0.5$, which separates the underdamped ($Q>0.5$) and overdamped ($Q<0.5$) regimes. $Q$ vs. $\omega_{n=1}^{ph,eff}$ for (**c**) $BaTiO_3$ and (**d**) $LiNbO_3$ membranes. Dashed lines are analytical calculations from Eq. (21). The upper horizontal axes show the corresponding membrane thickness $d$ when varying $\omega_{n=1}^{ph,eff}$ from 1 GHz to sub-THz. The thickness value is calculated analytically assuming weak damping. Listed from bottom to top, the four dashed lines for $BaTiO_3$ correspond to the damping coefficients pairs ($\beta$, $\gamma_{11}^{L}$) of ($10^{-13}$, $10^{-5}$), ($10^{-14}$, $10^{-6}$), ($10^{-15}$, $10^{-7}$), ($10^{-16}$, $10^{-8}$). For $LiNbO_3$, the corresponding damping coefficients pairs are ($10^{-14}$, $10^{-4}$), ($10^{-16}$, $10^{-6}$), ($10^{-18}$, $10^{-8}$), ($5.4\times10^{-20}$, $5.4\times10^{-10}$). These ten dots are also indicated in (**a,b**). The units of $\beta$ and $\gamma_{11}^{L}$ are s and Ω·m, respectively. The open symbols indicate $Q$ extracted from DPFM simulations, where the membrane thickness $d$ varies from 10 to 550 nm.

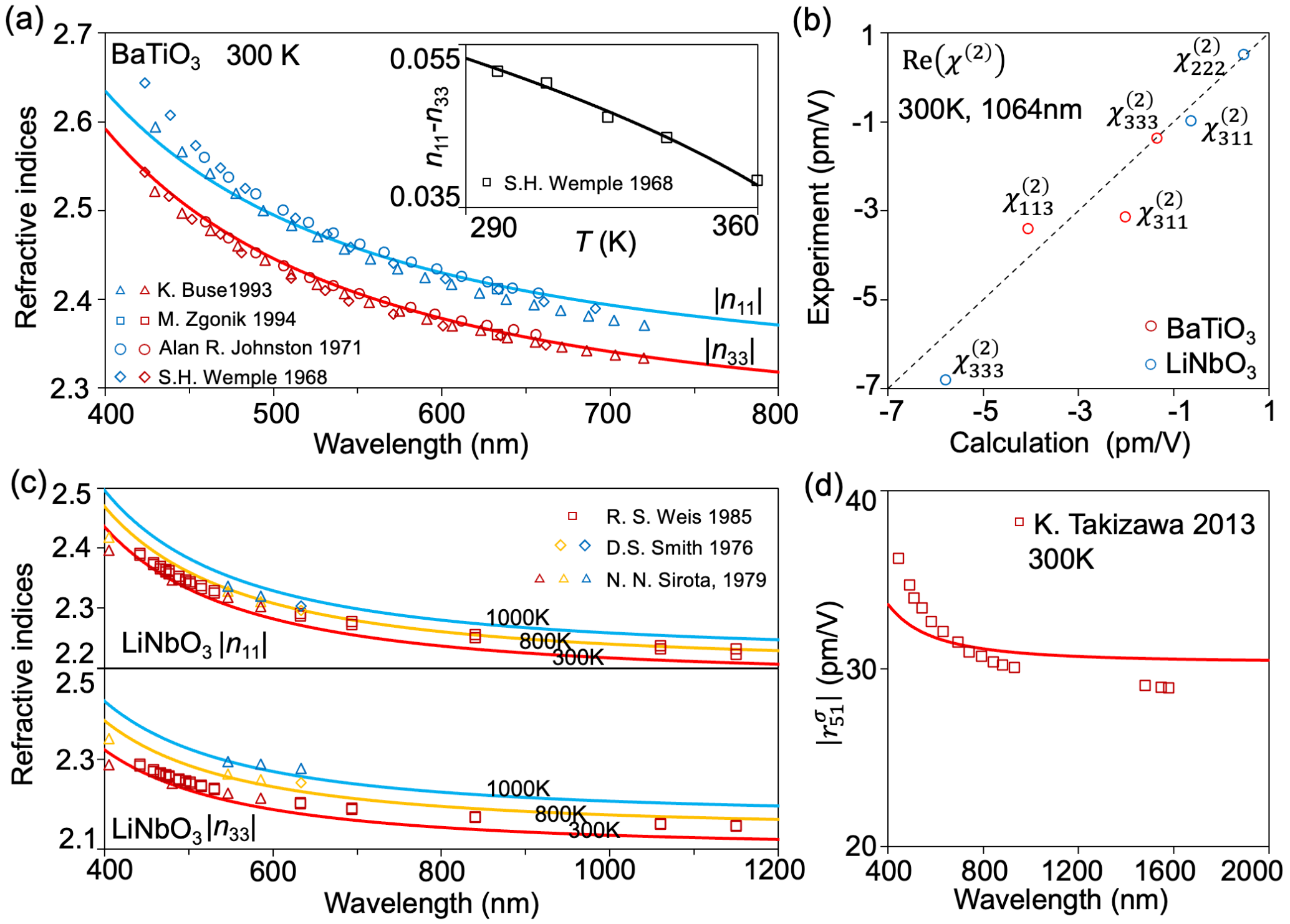

**Figure 5**. (**a**) Moduli of the refractive index $|n_{11}|$ and $|n_{33}|$ of bulk $BaTiO_3$ crystal as a function of optical wavelength at $T$=300 K. The inset shows the birefringence, $\Delta n=|n_{11}|-|n_{33}|$. Experimental data are extracted from [42,70–72]. (b) Parity plot comparing the calculated and experimentally measured real part of the nonlinear optical coefficients $\chi^{(2)}_{113}$, $\chi^{(2)}_{311}$, $\chi^{(2)}_{333}$ of bulk $BaTiO_3$ crystal and $\chi^{(2)}_{222}$, $\chi^{(2)}_{311}$, $\chi^{(2)}_{333}$ of bulk $LiNbO_3$ crystal, both at the wavelength $\lambda$=1064 nm and temperature $T$=300 K. Experimental data are extracted from [73] . (c) Moduli of the refractive index $|n_{11}|$ and $|n_{33}|$ of $LiNbO_3$ as a function of optical wavelength at $T$=300 K, 800 K, and 1000 K. Experimental data are extracted from [67–69]. (d) Modulus of the unclamped d.c. EO coefficient $r^{\sigma}_{51}(\omega;0)$ of $LiNbO_3$ as a function of optical wavelength at $T$=300 K. Experimental data are extracted from [74] Solid lines in (a,c,d) indicate results obtained from analytical calculation.